\documentclass[aip,jcp,reprint,amsmath,amssymb,floatfix]{revtex4-2}
\usepackage[T1]{fontenc}
\usepackage[utf8]{inputenc}
\usepackage{lmodern}
\usepackage{textcomp}
\usepackage{graphicx}
\usepackage{xcolor}
\usepackage{booktabs}
\usepackage{microtype}
\usepackage{hyperref}
\usepackage{xurl}
\hypersetup{hidelinks,
  pdftitle={Order and Packing of Hard Particles in Two Dimensions},
  pdfauthor={Gerardo Odriozola},
  pdfcreator={PDFLaTeX with AIP REVTeX 4.2}}
\begin{document}
\title{Order and Packing of Hard Particles in Two Dimensions:
Shape, Symmetry, and Phase Boundaries}
\author{Gerardo Odriozola}
\email{godriozo@azc.uam.mx}
\affiliation{Área de Física de Procesos Irreversibles,
División de Ciencias Básicas e Ingeniería,
Universidad Autónoma Metropolitana-Azcapotzalco,
Av. San Pablo 180, 02200 Ciudad de México, México}

\begin{abstract}
How does particle shape determine the route by which a two-dimensional
solid melts? We compare theory and simulations of planar hard particles
with experiments on colloidal monolayers, distinguishing positional,
bond-orientational, and body-orientational order. Even monodisperse
systems melt directly or through one or more intermediate phases.
In two-step melting, both transitions can be continuous, or a first-order
transition can occur at either step. Rounded squares and superdisks
illustrate the sensitivity to contour at fixed particle symmetry.
At comparable roundness, simulations report polycrystalline domains
for rounded squares and homogeneous orientationally ordered fluids for
superdisks. We also examine how composition and dispersity affect
ordering and how packing degeneracy contributes to solid stability.
To test how much of the ordering sequence follows from pair geometry,
we compare angular components of the excluded area with reported
orientational onsets. Scaled-particle theory (SPT) underestimates every
sampled nematic onset density and overestimates every rhombatic or
tetratic one. Empirical corrections reduce density errors on the same
data but still misidentify the favored symmetry at several onsets.
These results motivate simulations that follow local order and defects
as the contour varies, to determine which intermediate phases survive
and where the melting route changes.
\end{abstract}
\maketitle
\noindent{\footnotesize\itshape
This article has been submitted to The Journal of Chemical Physics.
After publication, it will be available at
\href{https://pubs.aip.org/aip/jcp}{pubs.aip.org/aip/jcp}.\par}

\section{Introduction}

Particles need no attraction to form an ordered phase
\cite{Royall2024HardSpheres,B16}. If they cannot overlap, crowding
alone can favor solids and fluids with aligned orientations. In three
dimensions, identical hard spheres undergo a first-order freezing
transition to a crystal with long-range positional order
\cite{AlderWainwright1957,WoodJacobson1957}. In two dimensions,
positional and orientational order can disappear at different densities.
Monodisperse hard disks illustrate this separation: a hexatic fluid,
with short-range positional correlations but algebraically decaying
bond correlations, intervenes between the solid and the isotropic
fluid \cite{B04,B05}. Planar systems thus provide a setting for
examining how particle geometry controls both the order that survives
and the transitions through which it is lost.

Hard particles order through entropy
\cite{Onsager1949,vanAnders2014,Frenkel2015Order}. All nonoverlapping
configurations have the same interaction energy, but shape determines
which are accessible. At fixed particle number and area (or volume),
maximizing configurational entropy minimizes the Helmholtz free energy.
Alignment is favored when the gain in positional freedom outweighs
the loss of rotational freedom.

Positional, body-orientational, and bond-orientational order can
develop independently. Body order describes particle orientations,
whereas bond order describes the directions of geometric links between
neighbors. The two can share the same angular symmetry. Three questions
guide this review. What is ordered? How far does the order persist?
How does it disappear?

In monodisperse
planar systems, elongated ellipses \cite{Xu2013HardEllipses,P2014_05_JCP},
rectangles \cite{DertliSpeck2025},
stadia---rectangles capped by semicircles, also called
two-dimensional spherocylinders---\cite{B07}, and superellipses
\cite{A03} can develop nematic order, with body axes correlated over
large distances. Regular polygons \cite{B19}, superdisks
\cite{P2020_12_PRE}, rounded squares \cite{B12}, rhombi
\cite{P2024_02_CMS}, and kites---two isosceles triangles joined along
their bases---\cite{Hou2020Kites} reveal further combinations of body,
bond, and positional order. Rounded squares with straight sides joined by
circular arcs \cite{B12} and superdisks with smoothly curved sides
\cite{P2020_12_PRE} offer a particularly close comparison. At fixed
fourfold symmetry, how small a change in contour can alter which
intermediate phases appear during melting?

This review compares simulations and theories of bulk hard particles
whose positions and orientations lie in a plane, including mixtures
and selected nonconvex shapes. Experimental monolayers and selected
soft-interaction models provide points of comparison. Relative sizes
and size distributions affect phase behavior
\cite{PronkFrenkel2004PolydisperseDisks,SampedroRuiz2019PolydisperseDisks,A11}
and disordered packing densities \cite{A29}. Comparisons account for
differences in sampling and phase identification.

Neither pair excluded area nor maximum packing alone determines
equilibrium phase stability \cite{B19,A17}. Packing supplies geometric
endpoints and candidate structures, whose stability at finite pressure
requires free-energy comparisons. Jamming depends on
mechanical constraints and preparation \cite{B18,Jiao2008SuperdiskPackings}.
Using disks as a benchmark, we compare phase diagrams across shapes
and examine how packing guides equilibrium sampling. We then test
how well mode-resolved excluded area predicts the onset of orientational
order and where collective correlations may be needed.

\section{Two-dimensional melting: theory and evidence}\label{two-dimensional-melting-a-reference-theory-not-a-mandatory-pathway}

\begin{figure}[tbp]
\centering
\includegraphics[width=\columnwidth]{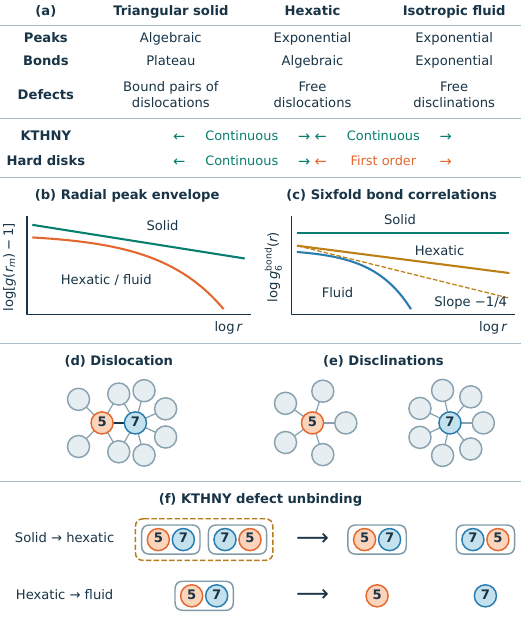}
\caption{Correlation regimes, melting routes, and local defects in
two-dimensional systems with triangular order. (a) Phase sequence and transition character
for the Kosterlitz--Thouless--Halperin--Nelson--Young (KTHNY) reference and hard disks. (b) Schematic log--log decay of
the radial peak envelope $g(r_m)-1$. (c) Sixfold bond correlations,
$g^{\mathrm{bond}}_6(r)$. The KTHNY hexatic has slope $-\eta_6$ with
$0<\eta_6\leq1/4$, reaching $-1/4$ at a continuous
hexatic--isotropic boundary. Curves illustrate asymptotic behaviors. (d) One dislocation has adjacent $5$--$7$ cores.
(e) An isolated five- or seven-coordinated core is a disclination.
(f) The two KTHNY unbinding steps: a bound pair of dislocations
separates while each retains its $5$--$7$ core. Subsequently,
the five- and seven-coordinated sites separate into free
disclinations. Continuous enclosures identify individual dislocations.
The dashed enclosure groups a bound pair.
Numbers give the coordination of the central disk.
For reviews of defect-mediated melting and its
correlation signatures, see Refs.~\onlinecite{Strandburg1988Melting,Gasser2010Melting}.}
\label{fig:melting-routes}
\end{figure}

In hard disks, both the solid and the hexatic can exhibit local sixfold
coordination (Fig.~\ref{fig:melting-routes}(a)). In the solid,
positional correlations decay algebraically
\cite{B32}.\footnote{Mermin ruled out true long-range positional order for a
class of pair potentials in the thermodynamic limit, but his original
proof was inconclusive for hard cores \cite{Mermin1968}. A later
translation-invariance extension includes equilibrium systems of hard particles
\cite{Richthammer2007}. These results restrict true long-range order.}
The directions between neighbors keep a common sixfold orientation at long range. In the hexatic fluid, positional correlations become short-ranged, but correlations between bond directions still decay as a power of distance
(Fig.~\ref{fig:melting-routes}(b,c)). Both are
short-ranged in the isotropic fluid. An anisotropic particle adds its
own orientation to this picture. The following observables measure these three kinds of order separately
\cite{B32,B04,B05}. Their dependence on system size is central to testing melting theory.

\subsection{Order parameters and spatial correlations}
\label{sec:order-observables}

\begin{figure}[tbp]
\centering
\includegraphics[width=\columnwidth]{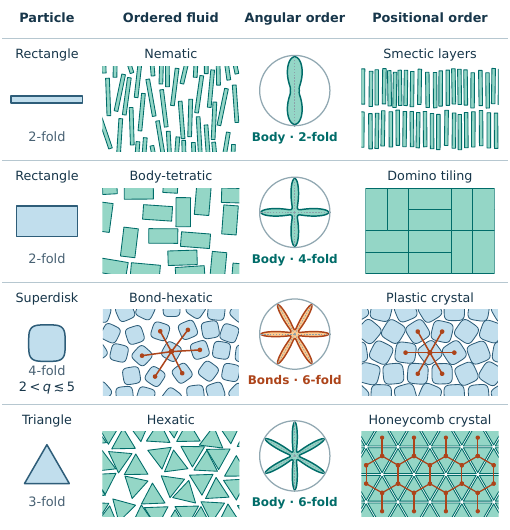}
\caption{Particle symmetry and collective order in planar hard-particle systems.
Each row compares an orientationally ordered fluid with a structure exhibiting
positional order. The polar sketches show preferred directions in the fluid
relative to a local reference axis. Green lobes indicate particle orientations
and orange lobes indicate bond directions. Orange lines join selected neighboring
centers. Long rectangles illustrate nematic alignment and smectic layering
\cite{DertliSpeck2025}. Rectangles of aspect ratio two illustrate body-tetratic
order and a close-packed domino tiling \cite{B08}. For superdisks ($q=4$ shown), the bond-hexatic fluid
borders a plastic crystal with a triangular lattice and disordered particle
orientations for $2<q\lesssim5$ \cite{P2020_12_PRE}. At $q=6$ the hexatic persists, but a
rhombatic fluid intervenes before the rhombic solid \cite{P2020_12_PRE}. For equilateral triangles, alternating orientations
produce sixfold body and bond order, while the centers in the crystal form
a honeycomb lattice \cite{B19}. The sketches illustrate local motifs.
Establishing the phases requires spatial correlations.}
\label{fig:particle-phase-symmetry}
\end{figure}

\paragraph{Definitions and conventions.}
Particle $i$ is placed at $\mathbf r_i$ and has $n_i$ selected neighbors,
collected in $\mathcal N_i$. The bond to neighbor $j$ makes an angle $\theta_{ij}$ and the particle
body an angle $\phi_i$ with the same fixed laboratory axis, usually
the $x$ axis. The local orientational fields are
\begin{equation}
\psi^{\mathrm{bond}}_p(i)=\frac{1}{n_i}
 \sum_{j\in\mathcal N_i}e^{ip\theta_{ij}},\qquad
\psi^{\mathrm{body}}_p(i)=e^{ip\phi_i}.
\label{eq:local-order}
\end{equation}
Here $p$ selects the relevant angular symmetry. For instance, $p=6$ for triangular bond order, $p=4$ for tetratic order, and $p=2$ for a nematic body axis. The body field is inapplicable to isotropic disks. Rotating the common reference axis changes the complex phases but not the
global amplitudes or the same-order correlations defined below.
The term $p$-atic denotes $p$-fold orientational symmetry, specifying
bonds or particle bodies. We use \emph{hexatic} and \emph{tetratic}
for sixfold and fourfold orientational order, respectively. Where the
distinction matters, we specify bond-hexatic or body-hexatic order,
and likewise bond-tetratic or body-tetratic order.
Figure~\ref{fig:particle-phase-symmetry} illustrates how the
same twofold particle symmetry can give rise to nematic or tetratic
order and how fourfold particles can develop sixfold bond order.
Averaging either field, written as $\psi_\alpha$, over the sample gives the global parameter $\Psi_\alpha=|N^{-1}\sum_i\psi_\alpha(i)|$. For the bond and body fields, the spatial correlations are
\begin{equation}
\begin{aligned}
g_\alpha(r)=
\operatorname{Re}\left\langle
\psi_\alpha(i)\psi_\alpha^*(j)
\right\rangle_{|\mathbf r_i-\mathbf r_j|\simeq r},
\\
\alpha\in\{\mathrm{bond}\,p,\mathrm{body}\,p\}.
\end{aligned}
\label{eq:global-and-correlations}
\end{equation}
The brackets average over pairs at the corresponding separation and over equilibrium configurations. For sixfold bond order, Fig.~\ref{fig:melting-routes}(c) shows the three possible long-distance behaviors of $g^{\mathrm{bond}}_6(r)$: plateau, algebraic and exponential decay.
Replacing one field by $\psi^{\mathrm{bond}}_p(i)$ and the other by
$\psi^{\mathrm{body}}_p(j)$ gives a bond--body cross-correlation,
which tests whether particle orientation follows the neighbor pattern.

The radial distribution function $g(r)$ measures pair separations
relative to an ideal gas at the same density. For a homogeneous
system of area $A$ with complete radial shells, a finite-$N$ normalization is
\begin{equation}
g(r)=\frac{A}{2\pi rN(N-1)}
\left\langle\sum_{i\ne j}\delta(r-|\mathbf r_i-\mathbf r_j|)
\right\rangle.
\label{eq:positional-correlation}
\end{equation}
In practice, the delta function is replaced by a distance bin.
Peaks above the ideal-gas baseline, $g(r)=1$, mark preferred neighbor distances. To follow how positional organization weakens with
distance, one can track the peak heights above unity,
$h_m=g(r_m)-1$, where $r_m$ is the position of the $m$th maximum
\cite{WojciechowskiFrenkel2004,Almudallal2014InverseMelting,P2024_02_CMS}.
The envelope of $h_m$ decays exponentially for short-range positional
order and algebraically for quasi-long-range order
(Fig.~\ref{fig:melting-routes}(b)). A few pronounced $g(r)$ peaks
alone establish only local packing.

Diffraction peaks in the structure factor $S(\mathbf q)$ reveal
preferred spacings and directions that radial averaging can obscure
\cite{B32,Almudallal2014InverseMelting}. Direction-resolved positional
correlations can decay with a different exponent from the radial peak
envelope. Measurements must follow the lattice orientation, which can
differ from the global bond-order direction \cite{B04,B05,B32,LiCiamarra2019}.

\paragraph{Finite-size scaling of order.}
A nonzero $\Psi_\alpha$ in one finite sample does not
establish long-range order. For orientational correlations, a nonzero
plateau at large $r$ means long-range order. Algebraic decay,
$g_\alpha(r)\sim r^{-\eta_\alpha}$, means quasi-long-range order.
An exponentially decaying envelope indicates short-range order.
For homogeneous planar systems at fixed density and fixed box aspect
ratio, the linear size grows as $L\propto N^{1/2}$. The
root-mean-square amplitude
$\Psi_{\alpha,\mathrm{rms}}=\sqrt{\langle\Psi_\alpha^2\rangle}$ scales for large system sizes as
\begin{widetext}
\begin{equation}
\Psi_{\alpha,\mathrm{rms}}(N)\sim
\begin{cases}
\text{a nonzero constant}, & \text{long-range order},\\
N^{-\eta_\alpha/4},\quad 0<\eta_\alpha<2,
  & \text{algebraic correlations},\\
N^{-1/2}, & \text{short-range order, }L\gg\xi_\alpha.
\end{cases}
\label{eq:order-size-scaling}
\end{equation}
\end{widetext}
Here $\xi_\alpha$ is the correlation length. The scaling follows by
summing the pair correlations in
$\langle\Psi_\alpha^2\rangle=N^{-2}\sum_{i,j}
\langle\psi_\alpha(i)\psi_\alpha^*(j)\rangle$.
Thus quasi-long-range order still vanishes in the thermodynamic limit,
but much more slowly than the finite-system amplitude of short-range
order. A linear system size smaller than $\xi_\alpha$ can hide this distinction
\cite{B05,B32,Vink2009HardNeedles}.

The allowed exponents depend on the field and the transition mechanism.
In the Kosterlitz--Thouless--Halperin--Nelson--Young (KTHNY) scenario,
the hexatic phase has $0<\eta^{\mathrm{bond}}_6\leq1/4$, with equality at a
continuous hexatic--isotropic transition \cite{B32}. The standard
Berezinskii--Kosterlitz--Thouless (BKT) scenario for a two-dimensional
nematic likewise gives $0<\eta^{\mathrm{body}}_2\leq1/4$
\cite{B29}. At that limiting exponent,
Eq.~\ref{eq:order-size-scaling} gives $\Psi_{\alpha,\mathrm{rms}}
\sim N^{-1/16}$, apart from critical logarithmic corrections.
For an independent tetratic field, the elementary-defect BKT scenario \cite{B29} also predicts a limiting exponent $1/4$, but this requires defects
around which its orientation turns by $\pi/2$. It is not a universal
bound for every fourfold observable. For instance, within the usual
Gaussian angle-fluctuation description, the fourth harmonic of a
nematic field has $\eta_4=4\eta_2$, and can reach $1$ rather than
$1/4$. Field definitions, defect assumptions, and possible first-order
transitions must therefore be checked before importing an exponent
criterion \cite{B29,B08}.

\paragraph{Choosing neighbors for bond order.}
The set $\mathcal N_i$ is part of the observable's definition.
Common choices are a distance cutoff, often at the first minimum of
$g(r)$ \cite{Mickel2013Neighbors}; a fixed number $k$ of nearest
particle centers \cite{Mickel2013Neighbors}; particles whose Voronoi
cells share an edge \cite{A04}, equivalently Delaunay neighbors
\cite{Mickel2013Neighbors}; or dynamic neighbors \cite{P2024_01_MP},
the distinct particles that collide with a reference particle during
a specified time window. Fixed-$k$ selection, such as four neighbors for a square pattern or six for a triangular one, imposes a coordination number and can obscure coordination defects. It also need not be reciprocal. Voronoi/Delaunay selection and dynamic neighbors both allow the
coordination number to fluctuate without a distance cutoff; the latter
instead depend on the chosen time window.
With unweighted Voronoi/Delaunay selection, however, a very short
shared Voronoi edge counts as much as a long one.
A weighted alternative replaces the equal bond weights $1/n_i$ in
Eq.~\ref{eq:local-order} by neighbor-specific weights proportional to
shared-edge length and normalized to sum to one, reducing the
influence of marginal neighbors
\cite{Mickel2013Neighbors,A04}.

These choices can substantially change bond-order amplitudes and
apparent ordering trends, not merely their numerical precision
\cite{Mickel2013Neighbors}. For example, Voronoi selection can add diagonal neighbors to a fluctuating square solid and strongly reduce its measured fourfold amplitude. In an idealized nearly square neighborhood, four axial bonds contribute positively to $\psi_4$ and two diagonal bonds negatively. Consequently, equal weighting gives $|\psi_4|\simeq(4-2)/6=1/3$, instead of $1$ for the four axial neighbors alone \cite{A04}. The physical phase does not depend on the measurement rule, but its inference from finite data may. Thus, fitted decay and transition estimates should be checked with more than one reasonable neighbor definition when the assignment is sensitive. For mixtures or strongly anisotropic particles, a center-distance rule also needs justification because center proximity need not mean surface proximity.

Table~\ref{tab:claim-evidence-guide} summarizes the evidence needed to identify phases and classify their boundaries.

\begin{table*}[tbp]
\centering
\caption{Schematic guide to interpreting claims about order. No single
entry is sufficient in every model and the required tests depend on the
proposed phase.}
\label{tab:claim-evidence-guide}
\small
\renewcommand{\arraystretch}{1.12}
\begin{tabular}{@{}p{3.2cm}p{5.8cm}p{5.8cm}@{}}
\toprule
\raggedright Question & \raggedright Evidence to seek & \raggedright Suggestive but insufficient on its own \tabularnewline
\midrule
\raggedright Which order persists?
& \raggedright Long-distance positional, bond-, and body-orientational correlations,
with system-size checks.
& \raggedright A structural snapshot or a nonzero global order parameter in one
finite system. \tabularnewline
\addlinespace
\raggedright Where is a boundary?
& \raggedright Scans in density or pressure combining correlations with the equation
of state and other phase-appropriate observables.
& \raggedright One peak, kink, or pressure loop without finite-size and sampling
checks. \tabularnewline
\addlinespace
\raggedright How is it crossed?
& \raggedright Bimodal probability densities of a global density or phase-distinguishing
order parameter \cite{P2014_05_JCP,DertliSpeck2025}, coexistence, interfacial scaling,
and size scaling of the compressibility peak (asymptotically
$\propto N$ for a first-order density jump);
or critical and defect behavior. Test across sizes, sampling times,
and fitting ranges.
& \raggedright One finite-size bimodal histogram, a growing compressibility peak
without a scaling test, phase names, or one compression--expansion
hysteresis cycle. \tabularnewline
\addlinespace
\raggedright Is a dense structure an equilibrium state?
& \raggedright Converged sampling of the target pressure ensemble from independent
starts, compared with the packing search.
& \raggedright A record packing fraction or a single compressed trajectory. \tabularnewline
\bottomrule
\end{tabular}
\end{table*}

\subsection{Defects and the KTHNY melting scenario}

Positional and bond order need not disappear together. A two-dimensional solid can resist shear even though long-wavelength fluctuations weaken its positional correlations \cite{B32}. Kosterlitz and Thouless connected the loss
of this rigidity to the separation of bound dislocations \cite{B29}.

For locally triangular order, the two relevant defects are easy to
picture. An elementary dislocation has adjacent five- and
seven-coordinated sites [Fig.~\ref{fig:melting-routes}(d)]. In this case, the particle rows no longer fit together as in a defect-free lattice. A disclination, by contrast, is an isolated five- or seven-coordinated site
[Fig.~\ref{fig:melting-routes}(e)]. Following the local bond orientation
around it gives a net rotation of $+\pi/3$ or $-\pi/3$, respectively.
A dislocation combines these two opposite defects, so their net
orientational winding cancels at large distances. In the solid,
dislocations remain bound in pairs with opposite lattice distortions
\cite{B32}.

Halperin and Nelson developed this idea into a theory for an equilibrium
triangular lattice on a smooth substrate. Under its assumptions, melting
occurs in two steps \cite{B30,B32}, illustrated in
Fig.~\ref{fig:melting-routes}(f). First, a bound pair separates into two free dislocations, each retaining its adjacent $5$--$7$ core. Free dislocations remove shear rigidity and make positional correlations short-ranged. The peak envelope $g(r_m)-1$ then changes from algebraic to exponential decay
[Fig.~\ref{fig:melting-routes}(b)]. At the same boundary,
$g^{\mathrm{bond}}_6(r)$ changes from a nonzero plateau to algebraic
decay, identifying the hexatic [Fig.~\ref{fig:melting-routes}(c)].
At the second boundary, the opposite disclinations themselves unbind.
Their free orientational winding makes $g^{\mathrm{bond}}_6(r)$
short-ranged as well, while the positional envelope remains
short-ranged. Hence, the fluid is now isotropic \cite{B30,B32}. Young refined
the interactions between dislocations \cite{B31}. Together, these contributions form the KTHNY theory. Testing this sequence requires correlations across length scales and
system sizes, together with thermodynamic and defect measurements
\cite{B32,B04,B05,A30}.

\subsection{Hard disks: evidence for a mixed melting route}

For hard disks, Bernard and Krauth found first-order coexistence
between the isotropic and hexatic fluids and a continuous
hexatic--solid boundary \cite{B04}. Engel et~al. \cite{B05} confirmed this mixed sequence using massively parallel local Monte Carlo, event-driven
molecular dynamics, and event-chain Monte Carlo
\cite{Bernard2009EventChain}. Bubble- and stripe-like domains and the
system-size dependence of the interfacial contribution to the pressure
loop supported coexistence \cite{B05}. In the homogeneous phase just
above coexistence, exponentially decaying positional correlations
together with persistent sixfold bond correlations identified the
ordered side as hexatic \cite{B05}. Disclinations can still contribute to the
loss of hexatic order, but the first-order hexatic--fluid transition
of hard disks does not follow the continuous KTHNY scenario.

Resolving this mixed route required separating finite-size signatures
from thermodynamic behavior. Early studies measured bond order and
its scaling \cite{B01,B02}, while Mak interpreted larger-system data
as compatible with continuous KTHNY-like melting and cautioned that
an equation-of-state loop could be a finite-size effect \cite{B03}.
The later coexistence evidence established the first-order fluid--hexatic
boundary \cite{B04,B05}, although locating the continuous
solid--hexatic boundary remains sensitive to system size, box geometry,
and slow relaxation \cite{B05,Li2022HardDiskHistory}. Experiments on a tilted colloidal
hard-sphere monolayer support the same mixed sequence \cite{B22},
with further evidence from bond-orientational relaxation and
Frank-elasticity measurements \cite{Thorneywork2018Frank}.
These quasi-2D spheres provide a physical comparison with the
strictly planar disk model \cite{B22}.

The hexatic is not restricted to an exactly hard repulsion.
Kapfer and Krauth studied circular particles with pair potentials
$U(r)=\epsilon(\sigma/r)^n$, whose increasing exponent $n$ makes
the repulsion steeper and approaches the hard-disk limit. They
found a hexatic phase across the sampled exponents, with a mixed
melting route for sufficiently steep repulsions and two continuous
boundaries for softer ones \cite{B20}. Larger-system tests by Nishikawa et~al. later found a continuous
fluid--hexatic transition at $n=8$ and $12$, but a first-order one
at $n=24$, moving the estimated crossover to between $n=12$ and $24$. Thus, softening can preserve the hexatic while changing
how it melts \cite{Nishikawa2023SoftDisks}.

Adding attraction can change the melting route further. The
two-dimensional Lennard--Jones system melts through a direct first-order
solid--liquid transition at low temperature, whereas a hexatic phase
intervenes at higher temperature, where attraction matters less
\cite{LiCiamarra2020LennardJones,Li2020AttractionMelting}.

Changing particle shape can also remove isotropic--hexatic coexistence
without softening the interaction. For a hard superdisk of
half-width $a$, the contour exponent $q$ is defined by
$|x|^q+|y|^q=a^q$ in particle-centered coordinates. Increasing $q$
from $2$ makes the disk progressively more square. The first-order
boundary weakens as the contour departs from the disk and is reported
to end slightly above $q\simeq4$, giving way to a continuous transition
\cite{P2020_12_PRE}. Regular hexagons likewise show continuous
isotropic--hexatic transitions, whereas the studied polygons with 7--14
sides retain the disk-like first-order boundary \cite{B19}.
In these comparisons, steeper repulsions for circular particles and
more disk-like contours for hard particles both favor the first-order
isotropic--hexatic boundary of the hard-disk limit. The next section
examines how broader shape changes alter the ordered phases themselves.

\begin{figure*}[tp]
\centering
\includegraphics[width=\textwidth]{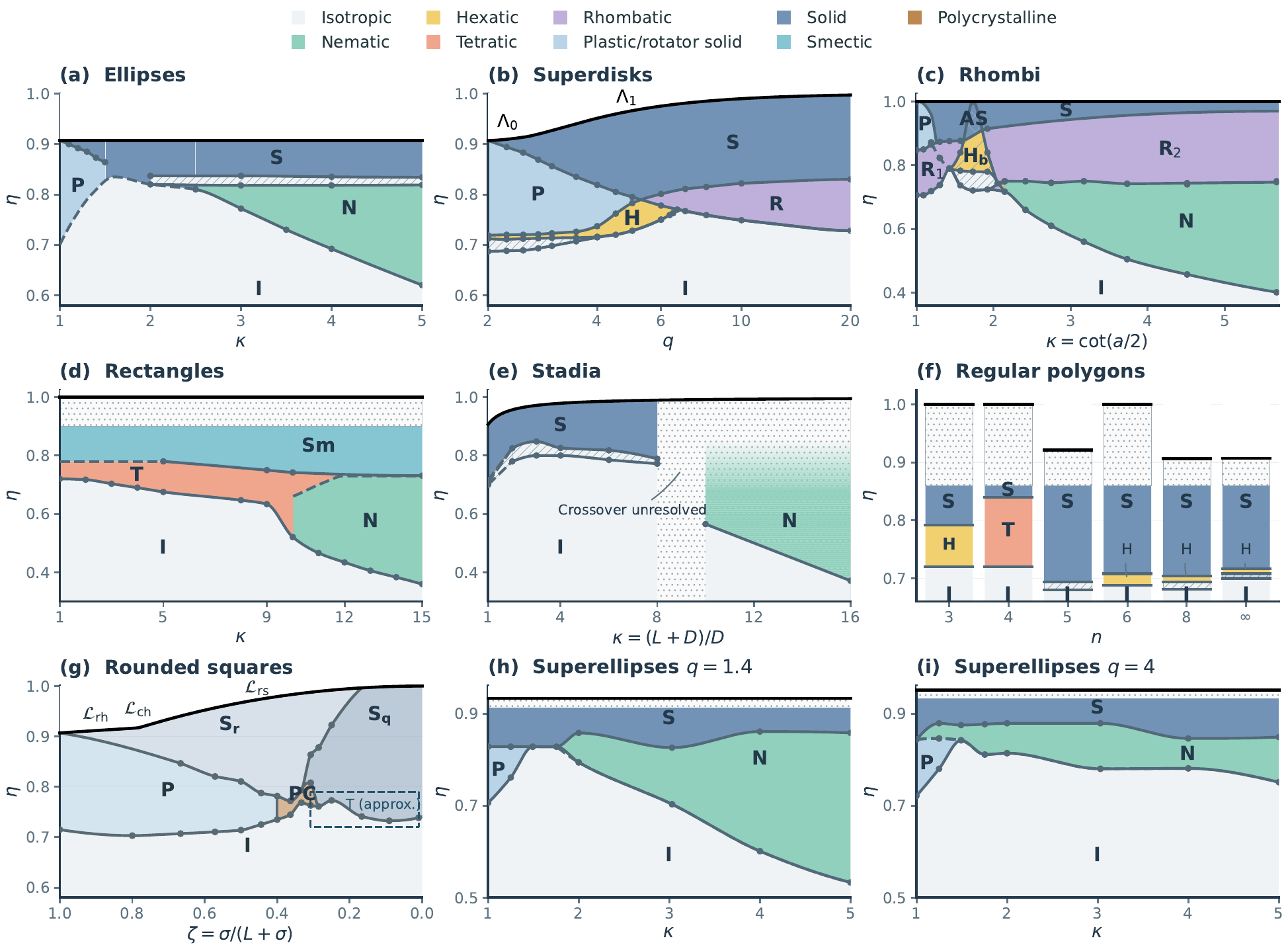}
\caption{Comparative phase maps for strictly planar hard particles.
Markers show extracted plotting coordinates; curves are guides to the eye.
Black lines show the packing endpoints discussed in the high-density
section. Diagonal hatching marks coexistence and dots mark
out-of-scope regions.
(a) Ellipses \cite{P2014_05_JCP}.
(b) Superdisks \cite{P2020_12_PRE}, on a logarithmic $q$ axis;
solid polymorphs are combined. Labels $\Lambda_0$ and $\Lambda_1$
identify the packing branches \cite{Jiao2008SuperdiskPackings}.
(c) Rhombi \cite{P2024_02_CMS}: $R_1/R_2$ have lower/higher
twofold body order; $H_b$ denotes a body-hexatic fluid; AS is the
aperiodic-solid region.
(d) Rectangles \cite{DertliSpeck2025}.
(e) Stadia \cite{B07}, converted from $L/D$ to $\kappa=(L+D)/D$.
Nematic shading fades upward because its upper boundary was not
determined. Dashed connections to the first stadia data are schematic.
(f) Selected polygon solid--fluid transition intervals \cite{B19}.
For triangles, H denotes hexatic order in both bonds and particle orientations.
In (e,f), disk transition data at the circular endpoints come from
Refs.~\onlinecite{B04,B05}.
(g) Rounded squares \cite{B12}, using the corner roundness
$\zeta=\sigma/(L+\sigma)$. Labels $S_r/S_q$ denote rhombic/square
solids; the dashed outline reproduces the source's approximate tetratic region.
Labels $\mathcal L_{\mathrm{rh}}$, $\mathcal L_{\mathrm{ch}}$, and
$\mathcal L_{\mathrm{rs}}$ identify the rhombic, intermediate chiral,
and rounded-square packing structures \cite{Carmichael2013Chirality}.
(h,i) Superellipses with $q=1.4$ and $4$, respectively \cite{A03}.
Solid variants are combined; tapered plastic/nematic windows indicate
interpolated endpoints.
Source readings and their precision are documented in
Sections~S1, S2, and S5 of the supplementary material.}
\label{fig:comparative-phase-maps}
\end{figure*}

\section{Shape and symmetry in planar phase diagrams}\label{shape-and-symmetry-from-the-polygon-map-to-experimental-tetratic-order}

Departures from the disk introduce a body orientation and new packing
possibilities. Ellipses isolate the effect of elongation, while
superdisks vary the curvature of sides and corners at fixed aspect
ratio. Superellipses combine both changes. Polygons, rhombi, and kites
highlight the roles of symmetry and tiling.

The occupied-area fraction $\eta$ is the total particle area divided
by the system area $A$. For $N$ identical particles of area $A_p$,
$\eta=NA_p/A$.
The aspect ratio $\kappa\geq1$ compares the longer and shorter
overall particle extents. Shape-specific definitions are given below.
The supplementary material (SM) documents source conventions, reading
precision, and simulation protocols in Sections~S1 and S2, and tabulates
the density and pressure inputs in Section~S5.

In Fig.~\ref{fig:comparative-phase-maps}, moving upward follows
compression at fixed shape, while moving horizontally changes particle
geometry.
The thick black lines mark established packing limits or candidate
packing densities, as distinguished in Table~\ref{tab:bulk-packing}.

\subsection{Elongation and contour: ellipses, superdisks, and superellipses}

\begin{figure}[tbp]
\centering
\includegraphics[width=\columnwidth]{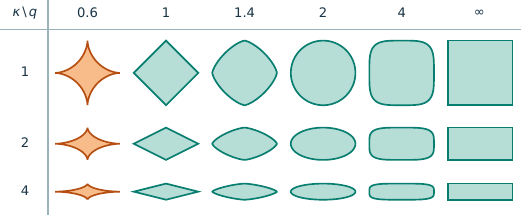}
\caption{The superellipse family defined by
Eq.~\ref{eq:superellipse-contour}. Columns change the contour
exponent $q$. Rows change the elongation $\kappa$.
All shapes have the same horizontal extent, so increasing
$\kappa$ reduces their vertical extent. The $q=2$ column gives
disks and ellipses. The last shows the exact square and rectangle
limits as $q\to\infty$, not finite-exponent contours.
At $q=1$, the contours are rhombi. For $\kappa=1$ this is a square
rotated relative to the limiting square at $q\to\infty$.
Orange identifies nonconvex contours ($0<q<1$, illustrated at
$q=0.6$). Green identifies convex contours ($q\geq1$).
These colors distinguish geometry \cite{Jiao2008SuperdiskPackings};
phase behavior is discussed separately \cite{A03}.}
\label{fig:superellipse-family}
\end{figure}

Ellipses and superdisks belong to one geometric family.
In coordinates $(x,y)$ measured from the particle center along its
principal axes, the superellipse boundary is
\begin{equation}
\left|\frac{x}{r_x}\right|^q+
\left|\frac{y}{r_y}\right|^q=1,
\qquad \kappa=\frac{r_x}{r_y}\geq1,
\label{eq:superellipse-contour}
\end{equation}
where $r_x$ and $r_y$ are the half-extents along those axes.
Torres-D\'iaz et~al. denote the same exponent by $n$
\cite{A03}, whereas Jiao et~al. use $p$, so that $q=2p$
\cite{Jiao2008SuperdiskPackings}. Here $\kappa$ controls elongation and $q$ controls contour.
At $q=2$ the shape is an ellipse, or a disk if $\kappa=1$.
Equal half-extents give superdisks for any $q$.
Increasing $q$ above $2$ gives progressively squarer contours. In the limit $q\to\infty$, the shape is a rectangle, or a square if $\kappa=1$.
At $q=1$ the shape is a sharp rhombus. Between $1$ and $2$ it is
a rounded rhombus \cite{A03}.
Figure~\ref{fig:superellipse-family} shows these two controls
and the familiar shapes they connect. It also includes the
nonconvex branch $0<q<1$, whose contours have inward indentations
\cite{Jiao2008SuperdiskPackings}.

\paragraph{Near the disk limit: hexatic fluids and rotator solids.}
Near circularity, these families distinguish bond-orientational order in a
fluid from positional order in a solid with disordered body orientations. Hard disks have a hexatic fluid between the
isotropic fluid and the solid \cite{B04,B05}. A hexatic also survives
small departures from circularity in superdisks
\cite{P2020_12_PRE}. Near the disk, the dense phase can also
retain positional order without selecting a common orientation for
the particle bodies. Such plastic or rotator solids are reported for
weakly elongated ellipses \cite{Xu2013HardEllipses,P2014_05_JCP}, nearly circular
superdisks \cite{P2020_12_PRE}, and sufficiently rounded squares
\cite{B12}. The superellipse survey likewise finds plastic solids
for several weakly anisotropic contours \cite{A03}.

\paragraph{Ellipses: elongation with a smooth contour.}
Elongated particles introduce a preferred body axis. When these
axes align collectively, their common direction is called a nematic
director. The body correlation $g^{\mathrm{body}}_2(r)$ measures how this
alignment persists over distance. Excluded area favors alignment,
while long-wavelength angular fluctuations limit its spatial coherence
\cite{B28}.

Ellipses provide a smooth-contour example, with Monte Carlo
studies extending back to Vieillard-Baron \cite{VieillardBaron1972Ellipses}.
In constant-pressure
simulations, Cuesta and Frenkel found no nematic at aspect ratio $2$,
but reported one at $4$ and $6$. They interpreted the
isotropic--nematic transition as first order at $4$ and continuous
at $6$ \cite{B06}. The later replica-exchange Monte Carlo (REMC) study sampled aspect
ratios $1\leq\kappa\leq5$ [Fig.~\ref{fig:comparative-phase-maps}(a)]. It placed the onset of a stable nematic near
$\kappa\simeq2.4$ and reported a continuous isotropic--nematic
transition at every sampled aspect ratio in the nematic regime,
including $\kappa=4$ \cite{P2014_05_JCP}. An event-driven molecular-dynamics survey with $1\leq\kappa\leq9$
and area fractions up to $0.8$ found plastic solids for $\kappa\leq1.4$ and nematic states for
$\kappa\geq3$ \cite{Xu2013HardEllipses}.

A separate question arises for nearly circular ellipses. The
REMC study did not
resolve a narrow hexatic region, but explicitly anticipated one
between the isotropic fluid and the plastic solid
\cite{P2014_05_JCP}. The disk and superdisk results discussed above,
as well as hexatic phases in circular particles with soft repulsions
\cite{B20,Nishikawa2023SoftDisks}, support this expectation but do
not establish a hexatic region in hard noncircular ellipses.
Related simulations of weakly anisotropic particles with a Gay--Berne
potential also retain a hexatic and find a change in melting route
\cite{Fomin2025AnisotropyMelting}. This model includes soft repulsion
and attraction, both dependent on particle orientation. Its effective
shape is represented by an approximate orientation-dependent contact
distance rather than an exact geometric ellipse
\cite{P2011_08_JCP}.

\paragraph{Superdisks and rounded squares: contour at fixed symmetry.}
For $q\geq2$, superdisks vary from circles at $q=2$ towards squares as $q$ increases,
while retaining equal extent along their two principal axes,
as illustrated in the first row of Fig.~\ref{fig:superellipse-family}.
Beyond the near-disk hexatic regime, competition
between four- and sixfold bond order and particle orientation can
produce a rhombatic fluid and a three-step melting route
\cite{P2020_12_PRE} [Fig.~\ref{fig:comparative-phase-maps}(b)].

Avenda\~no and Escobedo studied a complementary family of squares
with rounded corners, which also interpolates between disks and
sharp squares while keeping fourfold particle symmetry. Unlike
superdisks, these particles retain
straight sides joined by circular corner arcs. Their simulations
find hexagonal rotator solids with disordered body orientations,
rhombic solids, and square order, depending on roundness. They also
report hexatic-like and tetratic-like intermediate regimes
\cite{B12} [Fig.~\ref{fig:comparative-phase-maps}(g)]. Comparing the two families therefore probes not only
corner rounding but also the role of straight sides in selecting
body and bond order.

\paragraph{Superellipses: combining elongation and contour.}
The superellipse survey finds nematic or tetratic fluids and plastic
solids at similar aspect ratios but different contour exponents
[Fig.~\ref{fig:comparative-phase-maps}(h,i)]. Rounding the corners weakens the tetratic window found for
sharp rectangles. Elongation alone therefore does not select the
phase \cite{A03}.

\subsection{Polygons, rhombi, and kites: particle and collective symmetry}

Polygons, rhombi, and kites test how particle symmetry fits the
arrangements available to neighboring particles.

\paragraph{Regular polygons: symmetry, tiling, and melting.}
Regular polygons explore the number of sides as a different control.
Changing this number varies rotational symmetry and contour together,
so their effects cannot be separated in this comparison \cite{B19}.
Anderson et~al. found three melting routes, depending on
how particle symmetry fits the local structure and the emerging solid.
Figure~\ref{fig:comparative-phase-maps}(f) compares the reported
solid--fluid transition intervals for the regular polygons.
Equilateral triangles and regular hexagons melt in two continuous
steps through a hexatic fluid, whereas squares follow the same route
through a tetratic fluid \cite{B19}.
For triangles, the intermediate phase is traditionally called
triatic. Each triangle has three nearest neighbors,
but alternating particle orientations yield sixfold bond order
\cite{B19}. The particle orientation distribution likewise has six
equally high peaks over $[0,2\pi)$, separated by $\pi/3$
\cite{MartinezRaton2018Triangles}. Regular pentagons instead undergo a single first-order
solid--isotropic transition, with no intermediate phase
\cite{B19}. The authors combine equations of state, correlations,
defects, and large systems to classify these routes.
They found disk-like melting---a continuous solid--hexatic
transition followed by a first-order hexatic--isotropic one---for
all regular polygons studied with 7--14 sides, supporting the conjecture
that this route persists for all $n\geq7$ as directional entropic
interactions weaken towards the disk limit \cite{B19}.

The same study also tests whether the ability to fill the plane
without gaps explains the continuous route. Alongside the regular
polygons, it includes the irregular pentille pentagon, associated
with the Cairo pentagonal tiling. Its two
edge lengths allow a space-filling tiling with fourfold symmetry,
yet it melts through a single first-order solid--isotropic
transition, without an intermediate hexatic phase
\cite{B19}. Thus perfect tiling alone does not
select continuous melting. The authors instead emphasize how
the local arrangements favored in the dense fluid match those
of the emerging solid \cite{B19}.
Assembly studies of one- and two-component planar regular polygons
likewise distinguish geometric tilings from accessible structures:
entropy alone assembles only a subset of the Archimedean tilings
in the tested models, while others require additional attractive interactions
\cite{Millan2014ArchimedeanTilings}.

As with the rounded squares discussed above, rounding triangle corners
can change the assembly symmetry while preserving the particle's
rotational symmetry, here threefold. Compression of identical planar
rounded triangles can produce local chiral domains from achiral particles
\cite{Carmichael2013Chirality}; their competing dense motifs are discussed
in Section~\ref{sec:packing-families}. Such chirality does not require
rounding: simulations of identical planar hard equilateral and right
isosceles triangles also find dense chiral structures and segregation of
oppositely handed arrangements \cite{Gantapara2015Triangles}.

\paragraph{Rhombi: changing the internal angle.}
Rhombi vary the internal angle instead of rounding the contour.
Their elongation can be measured by the ratio of the long to the
short diagonal, $\kappa=\cot(a/2)$, where $a$ is the smaller internal
angle. Decreasing $a$ makes the particle more elongated.
This is the same $\kappa=r_x/r_y$ used for superellipses in
Eq.~\ref{eq:superellipse-contour}.
Sufficiently elongated rhombi develop a nematic regime
\cite{P2024_02_CMS} [Fig.~\ref{fig:comparative-phase-maps}(c)];
its onset is compared with other contours in
Section~\ref{sec:phase-boundaries}.

Planar hard rhombi with a $60^{\circ}$ minor angle also fill the plane and
develop a body-hexatic fluid
\cite{Whitelam2012RhombusTiles,P2024_02_CMS}.
This fluid is labeled $H_b$ in
Fig.~\ref{fig:comparative-phase-maps}(c). Near $\eta\simeq0.74$, the REMC study reports a pressure
plateau, a compressibility peak, and non-Gaussian area-fraction
distributions, suggesting a first-order transition from the body-hexatic
to the isotropic fluid \cite{P2024_02_CMS}.
Earlier simulations found this orientational order near $\eta\simeq0.70$
\cite{Whitelam2012RhombusTiles}.

Truncating the two acute vertices of identical planar hard
$60^\circ$ rhombi provides a different contour control while retaining
the ability to tile the plane. Monte Carlo simulations report five
melting sequences, including first-order solid--mesophase transitions
followed by continuous or first-order transitions to the isotropic fluid
\cite{Jiang2023TruncatedRhombs}. The intermediate states include
bond-hexatic and body-hexatic fluids; for the most elongated
particles, their nematic or smectic character remains unresolved
\cite{Jiang2023TruncatedRhombs}.

Rhombus tilings can also emerge without rhombus-shaped particles. For example,
model molecules with directional attractions and selected rotational
symmetries self-assemble into networks equivalent to such tilings
\cite{Whitelam2015EmergentRhombusTilings}. These networks connect
rhombus tilings to molecular self-assembly on surfaces.

\paragraph{Kites: collective order without particle rotational symmetry.}
The kite family with one vertex fixed at $72^\circ$ includes a
rhombus when the opposite angle $\alpha=72^\circ$ \cite{Hou2020Kites}.
Monte Carlo simulations over $54^\circ\leq\alpha\leq144^\circ$
find body-hexatic fluids at $\alpha=54^\circ$--$66^\circ$,
denoted $H^{\mathrm{mo}}$ in the source, as in rhombi
\cite{Hou2020Kites}. For $72^\circ\leq\alpha\leq112^\circ$,
the intermediate fluid is body-tetratic, including for shapes without
rotational symmetry \cite{Hou2020Kites}.
Within this range, at $\alpha=90^\circ$--$108^\circ$, a tetragonal
rectangular solid (TRX) intervenes between the tetratic fluid and the
alternating striped solid (ASX). TRX retains positional and fourfold
body order, so it is not a plastic solid \cite{Hou2020Kites}.
At $\alpha=126^\circ$ and $144^\circ$, ASX instead melts directly
into the isotropic fluid through coexistence \cite{Hou2020Kites}.
As for regular polygons \cite{B19}, changing contour can remove the
ordered fluid. Here it does so within a family that retains its
ability to tile the plane (Section~\ref{sec:packing-families}).

\subsection{Elongated particles: from needles to finite-width models}

Increasing elongation connects the different contours to a common
zero-width limit. This provides a reference for the finite-width
stadia and rectangles discussed below.

\paragraph{Approaching needles: a common excluded-area limit.}
When the width
becomes negligible compared with the overall length $L$, an ellipse,
a stadium, a rectangle, or a rhombus approaches the
same straight hard segment. For two such segments at relative angle
$\Delta\phi$, the excluded area is
$L^2|\sin\Delta\phi|$. Thus, it is large when they cross at right
angles and vanishes when they are parallel. End caps, corners, and
side curvature no longer distinguish this limiting pair geometry.
Kulossa and Wagner calculated isotropic-fluid virial coefficients
up to eighth order for ellipses, stadia,
rectangles, planar lenses, and rhombi, treating hard needles as
their common limiting geometry \cite{KulossaWagner2024Virials}.
Normalizing each coefficient $B_j$ by $B_2^{j-1}$ makes this common
limit comparable across shapes, rather than comparing coefficients
in units of the vanishing particle area.

This common limit does not make a pair-only description exact.
The density-functional theory (DFT) study by Mart\'inez-Rat\'on et~al. emphasizes that, for the isotropic 2D needle fluid,
$B_3/B_2^2\simeq0.514$ remains finite. Thus three-particle
contributions do not disappear as the particles become thinner. Their theory
incorporates the third virial coefficient to address this limitation
of pair-only descriptions \cite{B09}. Calculations for hard needles
through $B_5$ also find a small $B_4$ and a negative $B_5$
\cite{FrenkelEppenga1985Needles}.

The needle limit is taken at fixed $L$ and finite scaled number
density $\rho L^2$. Occupied area fraction then vanishes while
excluded-area effects remain finite. By contrast, keeping a nonzero
occupied area fraction fixed as the particles become thinner requires
an increasing scaled number density $\rho L^2$. The rhombus study makes this distinction explicit
\cite{P2024_02_CMS}. Writing the long diagonal
as $L$, the particle area is $L^2/(2\kappa)$. Hence, at the
isotropic--nematic boundary,
\[
\eta_{\mathrm{IN}}
=\frac{\rho_{\mathrm{IN}}L^2}{2}\tan(a/2)
=\frac{\rho_{\mathrm{IN}}L^2}{2\kappa}.
\]
If the scaled transition density $\rho_{\mathrm{IN}}L^2$
approaches a finite needle-limit value, the occupied area fraction
at nematic onset falls towards zero as $1/\kappa$. Particles can
therefore occupy very little area yet still constrain one another's
orientations.

The needle fluid itself provides a simulation benchmark. Frenkel
and Eppenga studied infinitely thin hard rods with up to 3200
particles, finding evidence for algebraic nematic order and a
Kosterlitz--Thouless disclination-unbinding transition rather than
a first-order isotropic--nematic boundary
\cite{FrenkelEppenga1985Needles}.
Vink later tested the transition using grand-canonical simulations
and finite-size scaling, obtaining a critical orientational decay
exponent of $1/4$, consistent with the same transition scenario
\cite{Vink2009HardNeedles}.

\paragraph{Stadia and rectangles.}
Bates and Frenkel studied hard stadia to examine the dependence on
finite elongation. Long stadia
have algebraically decaying orientational correlations, while short stadia
were reported to melt directly from solid to isotropic fluid \cite{B07}.
Close to the disk limit, however, a narrow hexatic region may remain
unresolved. The elongation threshold for nematic order depends
on the system sizes studied \cite{B07}
[Fig.~\ref{fig:comparative-phase-maps}(e)].
A later study distinguishes
layered smectic states from denser solids in this model, while also
showing that its DFT overestimates nematic
stability relative to simulation \cite{A02}.

Flat sides also affect the angular preference. For rectangles, the area
excluded to a second particle has a minimum for parallel axes and
a secondary minimum for perpendicular axes. For short rectangles,
the latter offers a competing way to avoid overlap and helps favor
tetratic rather than exclusively nematic alignment \cite{B28}.

At aspect ratio
two, simulations distinguish a body-tetratic \emph{fluid} with no
established positional order from a
denser solid resembling a nonperiodic domino tiling \cite{B08}.
The two boundaries are consistent with a sequence of two continuous
transitions, although a first-order transition could not be
excluded \cite{B08}.
The proposed stability of the domino-like solid relative to competing
solids remains unresolved
\cite{B08} (Section~\ref{sec:packing-degeneracy}).

Dertli and Speck's constant-pressure map of strictly planar hard
rectangles, $1\leq\kappa\leq15$, identifies isotropic, tetratic,
nematic, and smectic regimes
[Fig.~\ref{fig:comparative-phase-maps}(d)]. At $\kappa=5$, the isotropic--tetratic
transition is consistent with continuous behavior, whereas hysteresis
and a bimodal area-fraction distribution support a weakly first-order
tetratic--smectic transition with a density gap of approximately $0.006$
\cite{DertliSpeck2025}. This reverses the order of continuous and
first-order transitions in disk melting.
Rounding rectangle corners connects this elongation problem with the
contour comparison above. Scaled-particle theory (SPT) likewise predicts
a shrinking tetratic region \cite{A11}.

\subsection{Phase boundaries and competing forms of order}
\label{sec:phase-boundaries}

\paragraph{Nematic onset and the width of the ordered-fluid window.}
Table~\ref{tab:nematic-onsets} compares the minimum elongation for
nematic order across contours. Figure~\ref{fig:comparative-phase-maps}
shows how the nematic density window evolves beyond each threshold.

For ellipses, the isotropic--nematic boundary falls with elongation
while the nematic--solid boundary changes little: the estimated window
widens from $\eta\simeq0.77$--$0.82$ at $\kappa=3$ to
$0.62$--$0.82$ at $\kappa=5$ \cite{P2014_05_JCP}.
For rhombi, it grows from almost zero near $a=50^{\circ}$
($\kappa\simeq2.1$) to roughly $\eta\simeq0.40$--$0.75$ at
$a=20^{\circ}$ ($\kappa\simeq5.7$) \cite{P2024_02_CMS}.
Their upper boundary instead leads to a rhombatic fluid, adding bond
order before solidification \cite{P2024_02_CMS}.
If this boundary remains at nonzero area fraction as $\kappa\to\infty$,
its scaled density $\rho L^2$ diverges at fixed long diagonal $L$,
placing it outside the finite-density needle limit.
This separates the finite-width rhombatic regime from the common
hard-needle benchmark.

For rectangles, a narrow nematic window near $\kappa\simeq9$
can terminate in a tetratic fluid before smectic ordering, whereas
at $\kappa=15$ the nematic spans $\eta\simeq0.36$--$0.73$
between isotropic and smectic phases \cite{DertliSpeck2025}.
For long stadia, the upper boundary remains undetermined; its plotted
continuation is extrapolated \cite{B07}.
Superellipses show contour-dependent windows and competition with
plastic order, especially for rounded rectangles, without clear
monotonic widening \cite{A03}.
Thus elongation often lowers the alignment density, while the competing
phase determines how far nematic stability extends on compression.

\begin{table*}[tbp]
\centering
\caption{Approximate onset of reported nematic regimes.
The elongation $\kappa$ is the ratio of the longer to the shorter
overall particle extent. For superellipses, $\kappa=r_x/r_y$;
for sharp rhombi,
$\kappa=\cot(a/2)$. For stadia,
$\kappa=(L+D)/D$, with straight-segment length $L$ and width $D$.
}
\label{tab:nematic-onsets}
\small
\renewcommand{\arraystretch}{1.1}
\begin{tabular}{@{}p{3.8cm}p{2.3cm}p{8.4cm}@{}}
\toprule
\raggedright Particle contour & \raggedright Approximate onset & \raggedright Basis and limitation \tabularnewline
\midrule
\raggedright Ellipses
& \raggedright $\kappa\simeq2.4$--$2.5$
& \raggedright REMC map: onset near $2.4$ \cite{P2014_05_JCP};
superellipse survey: nematic for $\kappa>2.5$ \cite{A03}. \tabularnewline
\addlinespace
\raggedright Sharp rhombi
& \raggedright $\kappa\simeq1.75$ or $2.1$
& \raggedright REMC estimate: $\kappa\simeq2.1$
\cite{P2024_02_CMS}. The superellipse map places the onset
near $\kappa\simeq1.75$ \cite{A03}.
\tabularnewline
\addlinespace
\raggedright Rounded rhombi ($q=1.4$)
& \raggedright $\kappa\gtrsim2$
& \raggedright Phase-map estimate: nematic for $\kappa>2$ \cite{A03}. \tabularnewline
\addlinespace
\raggedright Rounded rectangles ($q=4$)
& \raggedright $\kappa\simeq1.25$
& \raggedright Map-classified nematic near $\kappa\simeq1.25$, with
narrow phase intervals and nearby plastic order \cite{A03}. \tabularnewline
\addlinespace
\raggedright Stadia
& \raggedright $\kappa\simeq8$
& \raggedright Estimated crossover at $\kappa\simeq8$; nematic observed
at $\kappa=10$, but unresolved at $8$ in the sampled systems
\cite{B07}. \tabularnewline
\addlinespace
\raggedright Sharp rectangles
& \raggedright $\kappa\simeq9$
& \raggedright Constant-pressure map: the nematic window meets the isotropic
and tetratic regimes near $9$. Finite-size qualifications apply
\cite{DertliSpeck2025}. \tabularnewline
\bottomrule
\end{tabular}
\end{table*}

\paragraph{Free-energy predictions of orientational ordering.}
Free-energy theories connect these observed onsets to geometric
preferences for orientational order.
For a uniform fluid, DFT compares the
free energies of different distributions of particle orientations.
A bifurcation calculation asks when an initially isotropic
distribution becomes unstable to a small alignment. Within the theory,
this instability locates a continuous transition. However, if the transition
is first order, the equilibrium boundary must instead be determined
by a separate coexistence calculation.

SPT already distinguished the orientational
transitions of planar hard ellipses and rectangles \cite{Schlacken1998SPT}.
Calculations for rectangles and stadia relate twofold and fourfold
alignment to their angular excluded areas \cite{B24}. Including the
third virial coefficient enlarges the predicted tetratic region of
rectangles relative to a two-body treatment \cite{B09}.
For stadia, fundamental mixed measure DFT
also treats spatially nonuniform phases. It predicts a continuous
isotropic--nematic boundary within its mean-field description \cite{A02}.
Calculations for kites, including rhombi as a special case, extend the comparison
to nematic, body-tetratic, and body-hexatic order
\cite{MartinezRatonVelasco2020Kites}, including the fixed-$72^\circ$
vertex family studied in simulations \cite{Hou2020Kites}. These theories identify geometric preferences, but their transition
densities can differ substantially from simulations. A predicted nematic must also be tested
against competing layered or solid phases, not only the isotropic fluid.

\paragraph{The character of the isotropic--nematic transition.}
The needle benchmark is a BKT transition with an essential singularity
\cite{FrenkelEppenga1985Needles,Vink2009HardNeedles}.
For finite-width monodisperse hard particles, continuous
isotropic--nematic transitions are reported for ellipses
\cite{P2014_05_JCP}, rectangles \cite{DertliSpeck2025}, stadia
\cite{B07}, and elongated rhombi \cite{P2024_02_CMS}, despite the
earlier first-order assignment for ellipses at $\kappa=4$ \cite{B06}.
Nevertheless, approximate free-energy theories predict first-order
isotropic--nematic coexistence for some rectangle aspect ratios
\cite{B09}. For rounded rectangles, SPT
predicts that rounding weakens this coexistence, whereas sufficient
polydispersity can turn a continuous boundary into a first-order
one \cite{A11}.

\paragraph{Body-orientational ordering within solids.}
In the ellipse \cite{P2014_05_JCP}, superdisk
\cite{P2020_12_PRE}, and rounded-square maps \cite{B12},
approaching circularity expands the rotator solid's share of the
solid density window and confines body order to densities closer to
maximum packing. At the disk limit, the distinction disappears.
To compare these boundaries across families, we use the circularity deficit
$\epsilon=1-4\pi A_p/\mathcal{P}^2$, where $A_p$ is particle area and
$\mathcal{P}$ its perimeter. It is zero for a disk and measures
departure from a circular contour, rather than assigning different
families the same aspect ratio or corner-rounding parameter.

On this axis, the boundaries for superdisks \cite{P2020_12_PRE}
and rounded squares \cite{B12} lie close to one another,
whereas ellipses develop body order at higher area fractions for
similar circularity deficits \cite{P2014_05_JCP}. These boundaries are
compared in Fig.~S1(q) of the SM.
Rounded-rhombus superellipses add a further comparison, but their
sparsely sampled phase maps locate the boundary only within a density interval
\cite{A03}. These trends suggest that departure from circularity alone does not
select the ordering density.

Polygons also show why body-ordered need not mean that all
particles point in the same direction. Shen et~al. found
plastic solids with uniform body-orientation distributions for
five-, seven-, and eleven-sided polygons, but discrete preferred
orientations for eight-, nine-, and ten-sided polygons. Further
compression produces body-ordered solids that can have alternating
orientations and a different positional lattice
\cite{Shen2019PolygonPlasticSolids}.
For five-, seven-, and eleven-sided polygons, the plastic--body-ordered
solid transition occurs at progressively higher area fractions as the
number of sides increases and geometric anisotropy decreases.
This is consistent with a narrowing body-ordered window near the disk.
No plastic phase was observed for triangles, squares, hexagons, or dodecagons
in that study. The authors relate these differences to compatibility
between particle symmetry and the local solid environment
\cite{Shen2019PolygonPlasticSolids}.

\paragraph{Orientational order after loss of positional order.}
The ordered-fluid windows above show that body or bond order can
survive the loss of positional order, although pentagons melt directly
into the isotropic fluid \cite{B19}. A related question arises for
quasiperiodic solids: in a two-dimensional model with an isotropic
short-ranged pair potential, Martinsons et~al. found direct first-order
melting of decagonal quasicrystals rather than the
intermediate phase termed \emph{pentahedratic} in the corresponding
melting theory \cite{Martinsons2019QuasicrystalMelting}.
They also found that slow local changes in the quasiperiodic tiling
(phasonic rearrangements) can produce short-ranged positional
correlations while orientational correlations remain long-ranged,
complicating the identification of a distinct equilibrium phase
\cite{Martinsons2019QuasicrystalMelting}.

\paragraph{Densities at the loss of positional order.}
The area fraction $\eta_{\mathrm m}$ marks loss of positional order
on decompression. Table~\ref{tab:solid-boundaries} collects
representative estimates and the observables used to identify them.

\begin{table*}[tbp]
\centering
\caption{Representative occupied-area fractions near loss of positional
order in planar hard-particle models. A range can
denote coexistence or variation across shapes, as specified in the
last column. The smectic entry is included for comparison.}
\label{tab:solid-boundaries}
\small
\renewcommand{\arraystretch}{1.12}
\begin{tabular}{@{}p{3.1cm}p{2.7cm}p{8.7cm}@{}}
\toprule
\raggedright Particle family & \raggedright Area fraction & \raggedright Boundary and evidence \tabularnewline
\midrule
\raggedright Disks
& \raggedright $\eta_{\mathrm m}\simeq0.716$
& \raggedright Solid--hexatic boundary \cite{B04,B05}. \tabularnewline
\addlinespace
\raggedright Elongated ellipses
& \raggedright $\eta\simeq0.82$--$0.84$
& \raggedright Approximate nematic--solid coexistence interval for
$\kappa\simeq3$--$5$; weak dependence on elongation
\cite{P2014_05_JCP}. \tabularnewline
\addlinespace
\raggedright Superdisks
& \raggedright $\eta_{\mathrm m}\simeq0.72$--$0.83$
& \raggedright Variation from $q=2$ to $20$, not coexistence. The boundary rises
towards square-like contours
\cite{P2020_12_PRE}. \tabularnewline
\addlinespace
\raggedright Regular polygons
& \raggedright Shape-dependent
& \raggedright Triangles: $\simeq0.792$; squares: $\simeq0.84$;
hexagons: $\simeq0.704$. Pentagons have
isotropic--solid coexistence at $\simeq0.680$--$0.694$
\cite{B19}. \tabularnewline
\addlinespace
\raggedright Sharp rhombi
& \raggedright $\eta_{\mathrm m}\simeq0.85$--$0.97$
& \raggedright Approximate variation along the rhombic/rotator solid--fluid
branches away from $a\simeq60^{\circ}$; increasingly elongated
rhombi require higher density. The intervening AS
region around $a\simeq60^{\circ}$ has a different boundary \cite{P2024_02_CMS}. \tabularnewline
\addlinespace
\raggedright Rounded squares
& \raggedright $\eta_{\mathrm m}\simeq0.825$
& \raggedright Tetratic--square-solid boundary for $\zeta=0.286$
\cite{B12}. \tabularnewline
\addlinespace
\raggedright Kites
& \raggedright $\eta_{\mathrm m}\simeq0.787$--$0.799$
& \raggedright Tetratic--TRX boundary for $\alpha=90^\circ$--$108^\circ$;
variation across shapes, not coexistence \cite{Hou2020Kites}. \tabularnewline
\addlinespace
\raggedright Short stadia
& \raggedright $\eta\simeq0.78$--$0.85$
& \raggedright Envelope of isotropic--solid coexistence densities for the
sampled short stadia. The dependence on $L/D$ is nonmonotonic;
the solid--fluid boundary for long stadia was not determined
\cite{B07}. \tabularnewline
\addlinespace
\raggedright Long sharp rectangles
& \raggedright $\eta\simeq0.73$
& \raggedright Nematic--smectic boundary at $\kappa=15$, measured through
layer ordering \cite{DertliSpeck2025}. \tabularnewline
\bottomrule
\end{tabular}
\end{table*}

The estimates in Table~\ref{tab:solid-boundaries} show no common
monotonic dependence of $\eta_{\mathrm m}$ on elongation. In the
rhombus map, increasingly elongated
particles retain fluid mesophases to higher occupied areas,
leaving a narrower high-density solid region \cite{P2024_02_CMS}.
Superdisks show another tendency. Increasing $q$ raises both the
solid--fluid boundary and the
maximum packing fraction, leaving a roughly similar absolute
area-fraction interval for the solid \cite{P2020_12_PRE}.
These examples show that favoring alignment need not promote
positional solidification.

Comparing $\eta_{\mathrm m}$ requires matching the observables
used in each study. At the same overall elongation $\kappa=5$, the superellipse survey places the onset of solid regimes near $\eta\simeq0.78$
for sharp rhombi, $0.86$ for rhombus-like superellipses ($q=1.4$),
$0.82$ for ellipses, and $0.85$ for rectangle-like superellipses ($q=4$)
\cite{A03}. The reported onset for elongated sharp rhombi
\cite{A03} differs markedly from the solid--fluid boundary in the REMC map, which identifies intervening rhombatic fluids using positional
correlations \cite{P2024_02_CMS}.

Table~\ref{tab:shape-comparison}
collects the phase assignments, transition evidence, and main limitations
of representative single-component simulations, alongside an experimental
comparison for colloidal squares.

\begin{table*}[tp]
\caption{What representative single-component shape studies measured
and established. The first column gives sampled controls and particle
number $N$ where listed. Only the hard-disk interval denotes isotropic--hexatic coexistence.
Here $\eta$ is packing fraction, $\kappa$ is the major-to-minor extent
ratio, and $q$ is the superdisk/superellipse contour exponent.}
\label{tab:shape-comparison}
\centering
\small
\setlength{\tabcolsep}{3pt}
\renewcommand{\arraystretch}{1.05}
\begin{tabular}{@{}p{0.17\textwidth}p{0.35\textwidth}p{0.44\textwidth}@{}}
\toprule
\raggedright System, sampled control, and scale & \raggedright Observables and ordered phases &
\raggedright Transition pathway, evidence, and limitations \tabularnewline
\midrule
\raggedright Hard disks; $\eta\simeq0.700$--$0.716$;
$N$ up to $1024^2$\textsuperscript{,}\cite{B04,B05}
& \raggedright Positional and sixfold bond correlations. No distinct body axis.
Hexatic: short-range positional and quasi-long-range bond order.
& \raggedright First-order fluid--hexatic, then continuous hexatic--solid.
Equation of state, correlations, defects, and interfacial size scaling;
the upper boundary is more sensitive to size and solid relaxation. \tabularnewline

\addlinespace

\raggedright Regular polygons; $3\leq n_{\rm sides}\leq14$;
$N$ up to $\sim10^6$\textsuperscript{,}\cite{B19}
& \raggedright Positional, bond, and body order test symmetry compatibility.
Hexatic or tetratic fluids when an intermediate phase occurs.
& \raggedright Two continuous transitions, a single first-order transition, or a
mixed pathway. Equation of state, correlations, defects, and size scaling;
discrete shapes do not vary curvature and elongation independently. \tabularnewline

\addlinespace

\raggedright Kites; $\alpha=54^\circ$--$144^\circ$, opposite vertex $72^\circ$;
$N=3168$--$3876$ \cite{Hou2020Kites}
& \raggedright Positional and two-, four-, and sixfold body correlations.
Body-tetratic or body-hexatic fluids. TRX is a fourfold body-ordered solid.
& \raggedright Angle-dependent intermediate phases or direct isotropic--solid
coexistence. Isothermal--isobaric (NPT) decompression and canonical
(NVT) checks resolve narrow phases. \tabularnewline

\addlinespace

\raggedright Ellipses; $1\leq\kappa\leq5$;
$N\simeq400$ \cite{P2014_05_JCP}
& \raggedright Twofold body, sixfold bond, and positional order.
Plastic solid near the disk limit. Nematic at larger elongation.
A narrow hexatic remains unresolved.
& \raggedright Continuous isotropic--nematic; bimodal density distributions support
first-order boundaries involving positional order. REMC and
correlations. Small systems limit resolution of narrow $p$-atic regimes. \tabularnewline

\addlinespace

\raggedright Rectangles; $1\leq\kappa\leq15$;
$N\simeq1300$ \cite{DertliSpeck2025}
& \raggedright Two- and fourfold body order, angular distributions, and positional
order distinguish nematic, tetratic, and layered regimes.
& \raggedright Continuous isotropic--nematic. At $\kappa=5$, data support continuous
isotropic--tetratic and weakly discontinuous tetratic--smectic transitions.
Hysteresis and bimodal density distributions support coexistence;
slow relaxation and possible layer breakup limit extrapolation. \tabularnewline

\addlinespace

\raggedright Stadia; $L/D=1$--$15$ \cite{B07};
$L$ is the straight segment length
& \raggedright Body correlations and positional structure.
Long stadia support a nematic with algebraic orientational correlations;
short stadia melt directly to isotropic fluid.
& \raggedright Equation of state, orientational correlations, and size comparisons
support a continuous isotropic--nematic transition. The upper nematic
boundary was not determined. Its plotted continuation is extrapolated. \tabularnewline

\bottomrule
\end{tabular}
\end{table*}

\begin{table*}[tp]
\addtocounter{table}{-1}
\renewcommand{\theHtable}{\arabic{table}.continued}
\caption{(continued)}
\centering
\small
\setlength{\tabcolsep}{3pt}
\renewcommand{\arraystretch}{1.05}
\begin{tabular}{@{}p{0.17\textwidth}p{0.35\textwidth}p{0.44\textwidth}@{}}
\toprule
\raggedright System, sampled control, and scale & \raggedright Observables and ordered phases &
\raggedright Transition pathway, evidence, and limitations \tabularnewline
\midrule
\raggedright Superdisks; $2\leq q\leq20$;
$N=196$, selected $6400$ \cite{P2020_12_PRE}
& \raggedright Positional, four- and sixfold bond, and body correlations.
Bond-hexatic fluid; rhombatic fluid with coupled bond and body
quasi-long-range order.
& \raggedright Shape-dependent multistep melting, including three-stage pathways.
REMC and correlations at selected shapes;
the $p$-atic--solid boundary remains sensitive to size. \tabularnewline

\addlinespace

\raggedright Rounded squares; varied corner roundness;
$N=400$; selected checks up to $12288$ \cite{B12}
& \raggedright Body and bond order distinguish hexagonal rotator, rhombic, and square
solids; hexatic-like and tetratic-like intermediate regimes are reported.
& \raggedright Rounding-dependent ordering sequences. Compression/expansion,
equation of state, and larger-system checks. Small-system boundaries
and intermediate-phase classifications remain approximate. \tabularnewline

\addlinespace

\raggedright Rhombi; angle $20^\circ$--$90^\circ$ in $5^\circ$ steps;
$N=500$, selected $5000$ \cite{P2024_02_CMS}
& \raggedright Body correlations, positional structure, and tiling compatibility.
Rotator-like, symmetry-selected, and potentially aperiodic regimes;
body-hexatic order at $60^\circ$.
& \raggedright Angle-dependent sequences, with phase labels distinct from bond
$p$-atics. REMC, event-chain sampling, equation of state,
and selected correlations. Dense states retain an equilibration caveat. \tabularnewline

\addlinespace

\raggedright Superellipses; $\kappa=1$--$5$, varied $q$;
$N\simeq700$--$1000$ \cite{A03}
& \raggedright Nematic and body-tetratic order; conventional and geometrically
stretched bond observables. Nematic, tetratic, and plastic-solid regions
vary with elongation and curvature.
& \raggedright Broad symmetry map with deliberately coarse boundaries;
individual transition orders were not determined systematically.
Complementary order parameters. No pressure calculation. \tabularnewline

\addlinespace

\raggedright Colloidal squares; $\eta=0.5$--$0.733$;
$N\simeq900$--$1500$ per field \cite{A04}
& \raggedright Structure factor, fourfold bond and body correlations, and their
cross-correlation. Algebraically decaying bond-tetratic correlations between
isotropic fluid and square solid.
& \raggedright Structural evidence supports isotropic--tetratic--square-solid
ordering, without a fitted positional correlator. Boundary orders
and defect mechanisms remain unresolved;
field of view, domains, and neighbor definitions limit classification. \tabularnewline

\bottomrule
\end{tabular}
\end{table*}

\subsection{Mixtures: composition as an additional control}

Composition can change the melting route. Simulations of disk--pentagon mixtures
find compositions that follow the KTHNY melting pathway, although
pure disks and pentagons exhibit mixed and discontinuous melting,
respectively, in the studied model \cite{Li2023MixtureMelting}.
Binary and ternary mixtures of disks, pentagons, and hexagons also
exhibit eutectic compositions that solidify at higher densities
than their pure components \cite{Li2023MixtureMelting}.

Size bidispersity can also produce binary crystals without changing
particle contour. In additive planar hard-disk mixtures, event-driven
molecular dynamics finds spontaneous formation of the hexagonal binary
$H_2$ crystal at equimolar composition and suitable diameter ratios.
Competing single-component hexagonal crystals hinder its assembly at
intermediate densities, while long equilibration and particle exchanges
facilitate crystallization \cite{Rayavarapu2025BinaryDisks}. This connects
mixture phase behavior to the sampling problem discussed in
Section~\ref{sec:packing-sampling}.

Mixing shapes can also bring competing orientational symmetries into
the same fluid. Simulations of planar hard disk--square mixtures find a
near-critical ``mosaic'' region containing interspersed disk-rich clusters
with sixfold bond order and square-rich clusters with fourfold bond order
\cite{A23}. Positional correlations are
short-ranged, while fourfold and sixfold bond-orientational correlations decay
algebraically \cite{A23}. System-size scaling of composition fluctuations
supports the proximity to a critical point. The mosaic region occurs only
for some of the tested particle-size ratios \cite{A23}.

Local clustering of like particles need not imply incipient
demixing. In dense mixtures of hard squares and equilateral triangles
of equal side length, correlated Monte Carlo moves that exchanged a
square with a pair of triangles accelerated equilibration by about
two orders of magnitude. Near melting, the fluid remained macroscopically
homogeneous despite local clustering at the compositions studied
\cite{Tretiakov1997SquareTriangle}.

SPT extends the comparison to competing body-orientational orders. For rectangles mixed with disks or
stadia, composition can destabilize body-tetratic order in favor
of uniaxial nematic or isotropic phases and produce demixing
\cite{deLasHeras2007RectangularMixtures}. Calculations for
mixtures of squares and rectangles predict conditions under which
the rectangular component develops nematic order while the square
component retains body-tetratic order \cite{A25}. SPT
also treats mixtures of ellipses with different axis ratios or
areas, and ellipse--rectangle mixtures, relating body-orientational
ordering and demixing to the geometry of the two components
\cite{MartinezRaton2011EllipseMixtures}. For equal-area binary mixtures
of hard isosceles triangles with different aspect ratios, SPT even
predicts body-hexatic order for selected pairs whose pure components do
not stabilize it \cite{MartinezRaton2018Triangles}. 

\subsection{Beyond convex contours: indentations, arcs, and lobes}
The phase comparisons above concern convex particles. Nonconvex
contours add recesses and lobes as geometric controls beyond elongation,
corner rounding, and rotational symmetry \cite{Avendano2017NonconvexReview}. The $0<q<1$ superdisk branch and its stretched superellipses provide
examples within the family of Eq.~\ref{eq:superellipse-contour},
shown in orange in Fig.~\ref{fig:superellipse-family}
\cite{Jiao2008SuperdiskPackings}.

These shapes allow complementary contacts and can also develop
collective chirality. Moonlike particles, concave crosses, and curved triangles
have been studied as planar packing problems
\cite{Atkinson2012NonconvexPackings}. Joining two disks produces
lobed particles: equal disks form hard dimers or dumbbells
\cite{Wojciechowski1991Dimers}, whereas unequal lobes give the
``snowman'' geometry studied in planar packing experiments and
simulations \cite{Han2013Snowmen}.

Planar hard polygons with complementary indentations and protrusions
provide an assembly example. Here shaping rectangular halves and triangles
improves their association into square lattices \cite{Harper2015Allophiles}.
Complementarity also enables open structures: binary mixtures of planar
hard nonconvex triangular hosts and smaller guests form a honeycomb
host lattice enclosing the guests, without attractions
\cite{Moore2021HostGuest}. Varying guest size produces reentrant
assembly \cite{Moore2021HostGuest}.
Three-dimensional analogues use indented spheres
\cite{Odriozola2008KeyLock,Konig2008LockKey} or depletion-mediated
binding of colloidal locks and keys \cite{Sacanna2010LockKey}.

Piera{\'n}ski et~al.\ used steel balls on a vibrating plate
to model hard disks in two dimensions \cite{Pieranski1978Disks}.
Such driven systems provide qualitative evidence for ordering.
With the balls joined into rigid planar rings, cyclic tetramers
exhibited a rotator solid \cite{Branka1983Tetramers}, while
long-exposure photographs of cyclic pentamers revealed a sixfold
time-averaged density pattern around each lattice site despite the
fivefold particle symmetry \cite{Branka1984Pentamers}.

Monte Carlo free-energy calculations for hard cyclic pentamers
located two first-order transitions on decompression, from a rectangular
crystal to a triangular crystal and then to a fluid
\cite{Branka1991Pentamers}. Across the solid--solid transition, the local
density of the constituent disks around each lattice site changed from
approximately fivefold to nearly sixfold symmetry \cite{Branka1991Pentamers}.
In the triangular crystal, particle displacements and orientations remained
strongly coupled down to melting. At the higher densities of this phase,
local clusters resembled fragments of the rectangular crystal
\cite{Branka1993Pentamers}.

In mechanical simulations of cyclic hexamers, jump reorientations
occurred while orientational order persisted \cite{Branka1982Hexamers}.
In Monte Carlo simulations of the corresponding hard hexamers,
each a ring of six equal tangent disks, the hexamer axes tilted
relative to the axes of the hexagonal lattice at high pressure.
The tilt vanished on decompression before melting
\cite{Wojciechowski1984Hexamers}. The two possible senses of tilt
give mirror-related crystal structures even though the individual
hexamers are achiral.
Experiments on monodisperse, effectively hard Brownian square-cross
platelets in a monolayer find an achiral rhombic crystal followed on
compression by a square crystal with long-range chiral symmetry
breaking \cite{Zhao2014SquareCrosses}.
Molecular dynamics of identical achiral nonconvex polygonal platelets
confined to a plane also finds macroscopic chiral symmetry breaking
for selected particle symmetries, here with soft-repulsive interactions
\cite{Pakalidou2017ChiralPlatelets}.

Curved, thin particles shift the focus to
orientational modulation and layering. Models include three-segment
bow-shaped hard particles \cite{B13}, zigzag particles with competing
nematic and tilted layered order \cite{Varga2009Zigzag}, and
infinitesimally thin hard circular arcs \cite{RamirezGonzalez2021Arcs}.
Simulations comparing monodisperse zero-width zigzag and bow-shaped
particles also report a modulated nematic made of supramolecular
layers \cite{Tavarone2015BentNeedles}, anticipating the distinction
between director modulation and positional layering discussed below.

Circular arcs are open curved lines, not filled semidisks; an
aperture angle $\theta=\pi$ gives a semicircular arc. Despite their
zero particle area, their noncrossing constraint excludes space
for other arcs, so number density scaled by arc length or radius,
rather than occupied area fraction, describes compression.
Ram\'irez Gonz\'alez and Cinacchi find a quasi-nematic regime for
sufficiently small aperture angles at intermediate density.
On further compression, minor arcs form filaments, whereas major
arcs form round clusters whose centers organize on a triangular
lattice \cite{RamirezGonzalez2021Arcs}.

The filamentary phase illustrates why orientation alone cannot
identify a nematic. Both simulations and second-virial DFT
calculations reveal a density modulation across the filaments
\cite{RamirezGonzalez2024ArcFilaments}. Particle motion between filaments also resembles diffusion between
smectic layers \cite{RamirezGonzalez2024ArcFilaments}. These results argue against
identifying that phase as a splay(-bend) nematic, in which a
periodically varying director would not by itself imply positional
layering \cite{RamirezGonzalez2024ArcFilaments}.
Cinacchi later uses a model designed to favor such
director modulation to argue, within second-virial theory, against
the existence of a splay(-bend) nematic
\cite{Cinacchi2025SplayBend}.
The following subsection compares these predictions with experiments
on curved and bent colloidal rods.

\subsection{Experimental tests of body and bond order}

Tracking individual particles in colloidal monolayers distinguishes
positional, bond, and body order. Nearly monodisperse triangular platelets exhibit sixfold
body correlations and local racemic chiral offsets
\cite{Zhao2012Triatic}. Brownian rhombic platelets show crystal twinning
and an offset between body and lattice orientations \cite{Zhao2012Rhombi}.
Experiments on Brownian kite platelets with internal angles
$(72^\circ,90^\circ,108^\circ,90^\circ)$ or
$(72^\circ,99^\circ,90^\circ,99^\circ)$ show an
isotropic fluid, a hexagonal rotator crystal, and a square crystal
on compression \cite{Liu2021BrownianKites}. Their fourfold body and
bond order occurs in a positionally ordered solid, rather than
establishing the body-tetratic fluid found in hard-kite simulations
\cite{Liu2021BrownianKites,Hou2020Kites}.

Rounded hexagonal platelets and matching planar simulations distinguish
rotator, oriented, and rotationally frustrated solids
\cite{Hou2019Hexagons}. Brownian pentagons likewise show rotator order
and subsequent rotational arrest \cite{Zhao2009Pentagons}.

For square platelets, earlier Brownian experiments showed hexagonal rotator and rhombic
solids, without an observed fourfold phase \cite{Zhao2011Squares}.
Löffler et~al. instead study sharper-edged squares
that sediment into a monolayer. At intermediate density, their
structure factor shows four ring segments, while the denser square
solid has finite-width Bragg peaks. The fourfold bond correlation
decays algebraically. Together, these observations support a tetratic
fluid with no quasi-long-range positional order. Body order closely follows bond order, and no rotator solid appears \cite{A04}. This behavior is qualitatively
the same as that found in simulations of strictly planar monodisperse
hard squares, where body and bond order closely track one another
through the solid, tetratic, and isotropic regimes \cite{B19}.

For elongated particles, Tan et~al. used a
magnetic field to help superparamagnetic colloidal ellipsoids escape
metastable configurations and reported a density-driven
isotropic--nematic transition \cite{Tan2021ColloidalNematic}.
Field-assisted preparation and physical interactions must be considered
when comparing with ideal hard ellipses. Lithographic disks held on edge
provide an effective rectangular geometry, with short-range almost-tetratic
correlations near a nematic transition \cite{Zhao2007Rectangles}. 

Curved and bent colloidal rods provide a further test of the distinction
between orientational modulation and positional layering.
Fern\'andez-Rico et~al. identified splay-bend nematic order in
smoothly curved SU-8 colloidal rods near a planar wall, fitting the
modulated director and finding mostly flat number-density profiles
below the smectic onset \cite{FernandezRico2020ColloidalBananas}.
Kotni et~al. reported splay-bend nematic domains in sedimenting,
polydisperse bent silica rods, resolving director modulation between
nematic and smectic regions \cite{Kotni2022SplayBend}.
These experiments involve three-dimensional particles and differ from
strictly planar hard arcs.

For two-dimensional pentagonal quasicrystals, De and Pelcovits
predicted that dislocation unbinding leaves an intermediate phase with
short-range positional order and algebraically decaying fivefold
orientational correlations. Disclination unbinding then destroys this
orientational order \cite{DePelcovits1989Melting}.
In a Brownian monolayer of pre-assembled Penrose
kite and dart tiles, Wang and Mason reported signatures of a
fivefold pentatic liquid quasicrystalline phase, analogous to the
hexatic, after releasing the prepared tiling into a solution containing
a depletion agent \cite{WangMason2018Pentatic}. The orientational
analysis concerns larger-scale motifs, illustrating why motif, body,
and bond correlations must be distinguished \cite{WangMason2018Pentatic}.

Sensitivity to the choice of neighbors (Section~\ref{sec:order-observables}), the
finite field of view, and domains near the boundary limit
what can be concluded about transition order and the unbinding of
dislocations or disclinations.

\section{Maximum packing and equilibrium phase behavior}
\label{sec:bulk-packing}

\subsection{Packing limits and finite-pressure stability}

The packing limit $\eta_{\max}$ is the highest area fraction that
particles of a given shape can reach or approach without overlap.
Orientations may vary freely and arrangements may be aperiodic.
A periodic search yields a candidate density
$\eta_{\mathrm{cand}}\leq\eta_{\max}$. Optimality requires a separate
proof because a fixed cell occupancy can exclude denser structures
with larger repeat units \cite{Jiao2008SuperdiskPackings,
Atkinson2012NonconvexPackings}.

As pressure increases, the extra area per particle in looser packings
becomes more costly, and the equilibrium density approaches
$\eta_{\max}$. When several structures attain this limit, their
freedom to fluctuate can still distinguish them at finite pressure.
Pressure can also diverge in a compression run trapped below
$\eta_{\max}$ \cite{B18,P2018_10_PCCP}.
A jammed endpoint, a packing optimum, and a stable finite-pressure
solid therefore answer different questions
\cite{Cersonsky2018PackingSelfAssembly}.

\subsection{Packing across particle families}
\label{sec:packing-families}

Table~\ref{tab:bulk-packing} gathers the geometric endpoints and
reference constructions relevant to the phase maps, distinguishing
established maxima from candidates.

\begin{table*}[tp]
\centering
\caption{Packing endpoints and reference constructions for congruent
planar particles. The symbol $\eta_{\max}$ denotes established maxima.
Candidate densities show how densely the particles are known to pack.}
\label{tab:bulk-packing}
\small
\setlength{\tabcolsep}{4pt}
\renewcommand{\arraystretch}{1.15}
\begin{tabular}{@{}p{2.7cm}p{3.4cm}p{4.0cm}p{5.0cm}@{}}
\toprule
\raggedright Shape & \raggedright Density & \raggedright Structure & \raggedright Status and source \tabularnewline
\midrule
\raggedright Disks and ellipses
& \raggedright $\eta_{\max}=\pi/\sqrt{12}$
& \raggedright Triangular disk lattice and its affine images
& \raggedright Established, independent of ellipse $\kappa$
\cite{Thue1910DiskPacking,FejesToth1950Packing}. \tabularnewline
\addlinespace
\raggedright Rectangles and rhombi
& \raggedright $\eta_{\max}=1$
& \raggedright Parallel tilings
& \raggedright Exact geometric construction for finite $\kappa$. \tabularnewline
\addlinespace
\raggedright Regular triangles, squares, hexagons
& \raggedright $\eta_{\max}=1$
& \raggedright Plane tilings
& \raggedright Exact geometric construction. \tabularnewline
\addlinespace
\raggedright Kites, fixed $72^\circ$ vertex
& \raggedright $\eta_{\max}=1$
& \raggedright ASX tiling; rhombic at $\alpha=72^\circ$
& \raggedright Exact tiling endpoint for the simulated family \cite{Hou2020Kites}. \tabularnewline
\addlinespace
\raggedright Regular pentagons
& \raggedright $\eta_{\max}=(5-\sqrt5)/3$
& \raggedright Ice-ray double lattice
& \raggedright Computer-assisted proof \cite{HalesKusner2016PentagonPacking}. \tabularnewline
\addlinespace
\raggedright Regular octagons
& \raggedright $\eta_{\max}=4(3-\sqrt2)/7$
& \raggedright Optimal lattice
& \raggedright Optimal lattice \cite{Atkinson2012NonconvexPackings};
also the unrestricted maximum \cite{FejesToth1950Packing}. \tabularnewline
\addlinespace
\raggedright Superdisks, $q\geq2$
& \raggedright $\eta_{\max}^{\mathrm{SD}}(q)$, Eq.~\ref{eq:superdisk-packing}
& \raggedright Denser of $\Lambda_0,\Lambda_1$
& \raggedright Established maximum \cite{Glazunov1986Minkowski,FejesToth1950Packing};
packing construction \cite{Jiao2008SuperdiskPackings}. \tabularnewline
\addlinespace
\raggedright Superellipses, $q\geq1$
& \raggedright Same maximum as the corresponding superdisk
& \raggedright Affine images of optimal superdisk lattices
& \raggedright Established affine identity \cite{FejesToth1950Packing};
superdisk maximum \cite{Glazunov1986Minkowski}. \tabularnewline
\addlinespace
\raggedright Stadia
& \raggedright $\eta_{\mathrm{stad,cp}}(\kappa)$
& \raggedright Centered-rectangular lattice of aligned particles
& \raggedright Published close-packing expression and finite-density solid
\cite{A02}; candidate packing. \tabularnewline
\addlinespace
\raggedright Rounded squares
& \raggedright $\eta_{\mathrm{RS,cand}}(\zeta)$
& \raggedright Rounded-square, intermediate chiral, and rhombic motifs
& \raggedright Conjectured optimal structures \cite{Carmichael2013Chirality}; Eq.~\ref{eq:rounded-square-best-candidate}. \tabularnewline
\bottomrule
\end{tabular}
\end{table*}

\paragraph{Shapes that fill the plane.}
Rectangles and rhombi tile the plane at every finite aspect ratio,
so their maximum occupied-area fraction is exactly one. Regular
triangles, squares, and hexagons also attain one by tiling.
Their different melting routes share the same geometric ceiling
\cite{B19}.
The fixed-$72^\circ$ kite family also reaches $\eta_{\max}=1$.
Its ASX tiling uses two oppositely oriented particles per rectangular
cell, reducing to a rhombic tiling at $\alpha=72^\circ$
\cite{Hou2020Kites}.

\paragraph{Disks, ellipses, and affine constructions.}
The triangular packing of congruent disks attains
$\pi/\sqrt{12}\simeq0.9069$ \cite{Leppmeier2019Thue}. The
unrestricted maximum, allowing non-lattice arrangements, is known
as Thue's theorem \cite{Thue1910DiskPacking,FejesToth1950Packing}.
An affine deformation of this triangular packing gives congruent
planar ellipses with the same density. An affine map stretches both
particle area and cell area by the same factor, leaving their ratio
unchanged. Optimality does not follow from this construction alone. However,
Fejes T\'oth proved that no packing of congruent, centrally symmetric
convex particles in the plane can be denser than their best lattice
packing \cite{FejesToth1950Packing}. Thus, ellipses have
the same maximum as disks at every aspect ratio.

The equality of the congruent-disk and congruent-ellipse maxima
is specific to two dimensions. In three dimensions, Donev et~al.
constructed periodic packings of congruent ellipsoids with two
different particle orientations per cell that reach about $0.7707$,
above the $\pi/\sqrt{18}\simeq0.7405$ preserved by affine
deformations of the densest sphere packings
\cite{Donev2004CrystalEllipsoids}. This distinction had consequences for the phase diagram. Frenkel and Mulder's early diagram treated an affinely stretched
face-centered-cubic (fcc) packing, with aligned ellipsoids, as the
stable orientationally ordered solid
\cite{FrenkelMulder1985Ellipsoids}. Pfleiderer and Schilling later
found a more stable simple-monoclinic phase with two differently
oriented ellipsoids per cell (SM2), replacing stretched fcc in part
of the high-density diagram. A close-packed member of SM2 belongs
to Donev's packing family \cite{PfleidererSchilling2007SM2}.
Subsequent REMC studies revised the prolate and oblate
phase diagrams \cite{P2012_04_JCP} and used dense SM2 starting
structures to resolve the nearly spherical region
\cite{P2013_02_JCP}. The example illustrates how an incomplete set of candidate
structures can leave a stable phase out of a diagram. Dense-packing
searches can reveal such missing candidates, whose stability at
finite pressure must still be tested thermodynamically.

Returning to planar systems, allowing size dispersity removes the
congruent-particle restriction. In an ordered binary
hard-disk construction, small disks fill both triangular interstices
per large disk of a close-packed triangular lattice. With radius
ratio $R_{\mathrm S}/R_{\mathrm L}=2/\sqrt3-1\simeq0.154701$ and
small-disk number fraction $x_{\mathrm S}=2/3$, the packing fraction
is $0.950308$, above the monodisperse maximum
\cite{Uche2004BinaryDiskPackings}. An affine stretch of both disk sizes
preserves this density and gives size-bidisperse ellipses of a
common aspect ratio.

\paragraph{Superdisks and superellipses: optimal lattices and affine stretching.}
Jiao et~al. constructed the two Bravais-lattice families
$\Lambda_0$ and $\Lambda_1$ for superdisks \cite{Jiao2008SuperdiskPackings},
and subsequently described a procedure for verifying their
optimality for convex superdisks using Fejes T\'oth's theorem
\cite{Jiao2009SuperballPackings}. The unrestricted optimality
of the denser family follows from the critical-determinant
theorem of Glazunov et~al.
\cite{Glazunov1986Minkowski,Glazunov2016Minkowski}
together with Fejes T\'oth's planar theorem
\cite{FejesToth1950Packing}.
Section~S2 records the source conventions and their correspondence
with the cell areas below. The exponent used here is $q=2p$ in Jiao et~al.'s
notation. Their nonconvex constructions ($q<1$) lie outside these
optimality results \cite{Jiao2008SuperdiskPackings}.
For $q\geq2$, the denser branch changes near
$q=2.57250$ \cite{Glazunov2016Minkowski}.
For the unit contour $|x|^q+|y|^q\leq1$, the area and maximum
packing fraction are
\begin{equation}
 a_q=\frac{4\Gamma(1+1/q)^2}{\Gamma(1+2/q)},\qquad
 \eta_{\max}^{\mathrm{SD}}(q)=\frac{a_q}{\min(D_0,D_1)},
 \label{eq:superdisk-packing}
\end{equation}
where $\Gamma$ is the gamma function,
$D_0=2(2^q-1)^{1/q}$ and $D_1=4t(2u-t)$ are the cell
areas, $t=2^{-1/q}$, and $u>t$ solves $(u-t)^q+u^q=1$
\cite{P2020_12_PRE}.
The formula recovers the disk maximum at $q=2$ and approaches
the square tiling fraction as $q\to\infty$.
At high but finite pressure, superdisk simulations recover solids
with the corresponding $\Lambda_0$ and $\Lambda_1$ structures
\cite{P2020_12_PRE}.

An invertible affine stretch preserves packing fraction and maps
superdisk lattices onto superellipse lattices. For convex, centrally
symmetric particles, Fejes T\'oth's theorem therefore gives
\cite{FejesToth1950Packing}
\begin{equation}
 \eta_{\max}^{\mathrm{SE}}(q,\kappa)
 =\eta_{\max}^{\mathrm{SD}}(q),\qquad q\geq1.
 \label{eq:superellipse-packing-bound}
\end{equation}
The limiting shapes in Fig.~\ref{fig:superellipse-family} provide
checks: $q=1$ gives tiling rhombi, $q=2$ ellipses, and
$q\to\infty$ tiling rectangles at fixed $\kappa$.

\begin{figure*}[tp]
\centering
\includegraphics[width=\textwidth,trim=0 14bp 0 10.6bp,clip]{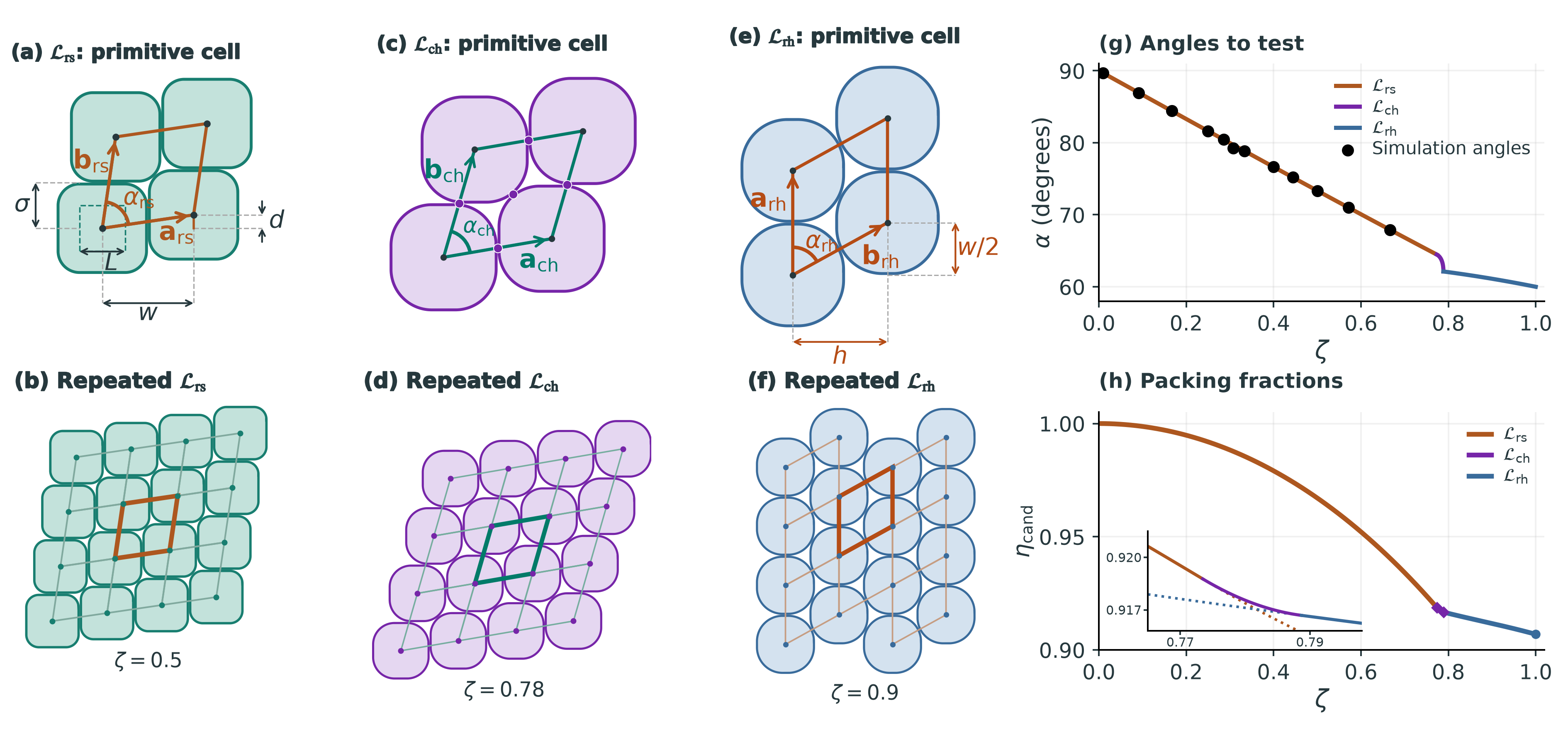}
\caption{Reconstruction of rounded-square packing structures previously
described by Carmichael and Shell \cite{Carmichael2013Chirality}.
All particles are parallel.
Each of the first three columns shows a primitive cell above its repeated
packing. (a,b) Rounded-square motif at $\zeta=0.5$, with
$\mathbf a_{\mathrm{rs}}=(w,d)$ and $\mathbf b_{\mathrm{rs}}=(d,w)$: four side and two corner
contacts. The dashed square is the core of side $L$. The corner diameter
is $\sigma$ and $w=L+\sigma$.
(c,d) Intermediate chiral structure at $\zeta=0.78$: two side and four corner
contacts. Dots in (c) mark contact points.
(e,f) Rhombic motif at $\zeta=0.9$, also with two side and
four corner contacts. Each cell contains one particle. Its vertices are
particle centers. (g) Cell angles compared with markers extracted from
the SM of Ref.~\onlinecite{B12}, which cover only the rounded-square motif.
(h) Candidate packing fractions, with an inset resolving the narrow chiral
interval. Dotted curves continue the rounded-square and rhombic constructions
beyond their selected ranges. Diamonds mark the two joins, where density and its
first derivative are continuous. These are not finite-pressure phase
boundaries. The rhombic motif reaches the disk maximum at $\zeta=1$.}
\label{fig:rounded-square-cell}
\end{figure*}

\paragraph{Regular polygons: Bravais and double-lattice packings.}
Regular polygons with an even number of sides are centrally symmetric.
Their densest packing can therefore be built by repeating a single
particle with the same orientation on a Bravais lattice \cite{FejesToth1950Packing}. This includes
squares, hexagons, octagons, decagons, dodecagons, and
tetradecagons in the phase survey. They belong to the same packing
class, not necessarily the same lattice geometry. Squares and
hexagons tile the plane, whereas regular octagons have
$\eta_{\max}=4(3-\sqrt2)/7\simeq0.9062$
\cite{Atkinson2012NonconvexPackings}.

Odd-sided regular polygons lack central symmetry and require a
separate discussion. Triangles tile with two opposite orientations,
not with a one-particle Bravais lattice.
Regular pentagons provide an established non-lattice example.
Hales and Kusner's computer-assisted proof gives
$\eta_{\max}=(5-\sqrt5)/3\simeq0.9213$, attained by the
double-lattice ice-ray packing with two alternating orientations
\cite{HalesKusner2016PentagonPacking}. This packing endpoint should
not be confused with the hexagonal positional solid measured near
melting in the hard-pentagon study \cite{B19}.
At higher pressure, simulations reported a first-order
solid--solid transition from a triangular rotator solid to a
striped solid. In this phase, particle orientations become ordered in
alternating rows pointing in opposite directions, while the
positional lattice deforms \cite{Schilling2005Pentagons}.
For regular heptagons, the densest known packing is also a double
lattice, with density about $0.89269$, but its unrestricted
optimality remains conjectural \cite{Torda2022PolygonPackings}.
Double-lattice candidates are also
available for nonagons, hendecagons, and tridecagons
\cite{Torda2022PolygonPackings}.
Thus ``ice-ray'' names the particular pentagon packing, whereas
``double lattice'' describes a broader construction consisting of two
translational sublattices related by inversion, giving opposite
particle orientations for these odd-sided polygons
\cite{Kuperberg1990DoubleLattice,Atkinson2012NonconvexPackings}.

\paragraph{Stadia: aligned layers and a packing endpoint.}
For a stadium of cap diameter $D$ and straight-segment length $L$,
$\kappa=(L+D)/D$. Wittmann et~al. describe the dense
solid as aligned layers, with neighboring layers shifted by half
a particle diameter \cite{A02}.
Its close-packed arrangement has rhombic primitive vectors
$(h,D/2)$ and $(h,-D/2)$, where $h=L+\sqrt3D/2$.
Equivalently, a centered-rectangular cell has vectors $(2h,0)$
and $(0,D)$, with particle centers at $(0,0)$ and $(h,D/2)$;
this conventional cell contains two particles.
The particle area is $LD+\pi D^2/4$. Their published close-packing
expression, written here using $\kappa=1+L/D$, is
\cite{A02}
\begin{equation}
 \eta_{\mathrm{stad,cp}}(\kappa)=
 \frac{\kappa-1+\pi/4}{\kappa-1+\sqrt3/2}.
 \label{eq:stadium-packing}
\end{equation}
It reproduces the disk endpoint at $\kappa=1$ and tends to one for
increasingly long stadia. Monte Carlo simulations also recover the
layered solid at finite density. For $L/D=4$ ($\kappa=5$),
the change from short-range to quasi-long-range positional
correlations within layers occurs around $\eta\simeq0.85$
\cite{A02}. This supports the connection
between the dense solid and the reported packing endpoint.

\paragraph{Rounded squares: three conjectured optimal structures.}
Carmichael and Shell described three lattice families conjectured to
achieve the densest packings of identical planar rounded squares,
including an intermediate chiral structure over a narrow shape interval,
despite the particles themselves being achiral
\cite{Carmichael2013Chirality}.
The lattices are denoted $\mathcal L_{\mathrm{rs}}$,
$\mathcal L_{\mathrm{rh}}$, and $\mathcal L_{\mathrm{ch}}$;
the subscripts refer to the rounded-square motif, rhombic motif,
and intermediate chiral structure, respectively.
Figure~\ref{fig:rounded-square-cell} shows the reconstructed
cells and compares their angles with simulation results
\cite{B12}.

The square core has side $L$, the rounded corners have diameter
$\sigma$, and the overall width is $w=L+\sigma$. The corner
roundness is $\zeta=\sigma/w$, as in Avenda\~no and Escobedo \cite{B12},
and the particle area is $A_p=w^2-(1-\pi/4)\sigma^2$.
The rounded-square motif has primitive vectors
$\mathbf a_{\mathrm{rs}}=(w,d)$ and $\mathbf b_{\mathrm{rs}}=(d,w)$, where
$d=c\sigma$ and $c=1-1/\sqrt2$. This gives
\begin{equation}
 \eta_{\mathrm{rs}}(\zeta)=\frac{1-(1-\pi/4)\zeta^2}{1-c^2\zeta^2},
 \qquad 0\leq\zeta\leq\zeta_{\mathrm{rs,ch}}=\frac1{1+c}.
 \label{eq:rounded-square-packing}
\end{equation}
The corresponding cell angle is
$\alpha_{\mathrm{rs}}=\pi/2-2\arctan(d/w)$.
It agrees with the published angles to within $0.5^\circ$ throughout
their sampled range (Fig.~\ref{fig:rounded-square-cell}(g)) \cite{B12}.

The intermediate chiral structure continuously connects the
rounded-square and rhombic motifs \cite{Carmichael2013Chirality}.
Writing $x=L/\sigma$, its cell area and packing fraction are
\begin{equation}
 D_{\mathrm{ch}}=\sigma^2\left[x(1+x)+\sqrt{x(2-x)^3}\right],
 \qquad \eta_{\mathrm{ch}}=A_p/D_{\mathrm{ch}},
 \label{eq:rounded-square-U-packing}
\end{equation}
for $2-\sqrt3\leq x\leq c$.
For the rhombic motif, $\mathbf a_{\mathrm{rh}}=(0,w)$ and $\mathbf b_{\mathrm{rh}}=(h,w/2)$, with
\begin{equation}
 h=L+\sqrt{\sigma^2-\frac{(\sigma-L)^2}{4}},\qquad
 \eta_{\mathrm{rh}}=\frac{A_p}{wh}.
 \label{eq:rounded-square-T-packing}
\end{equation}
This construction is valid for $L\leq\sigma$ and recovers the disk
packing fraction $\pi/\sqrt{12}$ at $L=0$.

The three structures give the candidate reference curve
\begin{equation}
 \eta_{\mathrm{RS,cand}}(\zeta)=
 \begin{cases}
  \eta_{\mathrm{rs}}(\zeta),&0\leq\zeta\leq\zeta_{\mathrm{rs,ch}},\\
  \eta_{\mathrm{ch}}(\zeta),&\zeta_{\mathrm{rs,ch}}\leq\zeta\leq\zeta_{\mathrm{ch,rh}},\\
  \eta_{\mathrm{rh}}(\zeta),&\zeta_{\mathrm{ch,rh}}\leq\zeta\leq1,
 \end{cases}
 \label{eq:rounded-square-best-candidate}
\end{equation}
where $\zeta_{\mathrm{rs,ch}}\simeq0.773459$ and
$\zeta_{\mathrm{ch,rh}}=1/(3-\sqrt3)\simeq0.788675$.
Density and its first derivative are continuous at both joins.

This curve lies above the finite-pressure state densities in the
published rounded-square phase map \cite{B12}. The angle data test only the rounded-square motif. Section~S3 gives the cell coordinates, their correspondence with the published constructions, and overlap checks. Section~S5.2 tabulates the source angles used in panel (g).

\paragraph{Rounded triangles: competing double-lattice motifs.}
As in the intermediate rounded-square structure
$\mathcal L_{\mathrm{ch}}$, rounded triangles can form chiral dense
assemblies \cite{Carmichael2013Chirality}. Carmichael and Shell construct
rounded equilateral triangles by adding a disk of radius $b$ to a
triangular core of side $l$, with $\chi=b/(l+b)$
\cite{Carmichael2013Chirality}. Within their double-lattice search,
the chiral \emph{diamond} motif is denser at small roundedness,
whereas the achiral \emph{stripe} motif wins above
$\chi\simeq0.2922$. Their densities meet near $0.93502$
\cite{Carmichael2013Chirality}. The two structures do not join
through equally dense intermediate lattices. Compression simulations
instead select a slightly less dense chiral \emph{zipper} motif below
the crossover; the diamond arrangement remains kinetically inaccessible
under the tested protocol \cite{Carmichael2013Chirality}.
This distinction illustrates how the densest candidate and the
structure reached during preparation can differ. Section~S3.3
records the published construction recipe. These double-lattice
candidates have no unrestricted optimality proof in that study.

\paragraph{Thin circular arcs: dense packings of intertwined groups.}
Major circular arcs provide a complementary packing problem.
Although infinitesimally thin, arcs with $\pi<\theta\leq2\pi$
have a finite maximum number density. Ram\'irez Gonz\'alez and
Cinacchi construct densest-known candidates by intertwining an
angle-dependent number of arcs into compact circular groups and
placing those groups on a triangular lattice
\cite{RamirezGonzalez2020ArcPackings}. Compression simulations
generally form groups with fewer arcs than the constructed optimum
\cite{RamirezGonzalez2020ArcPackings}.

\begin{figure*}[tp]
 \centering
 \includegraphics[width=\textwidth,height=0.72\textheight,keepaspectratio]{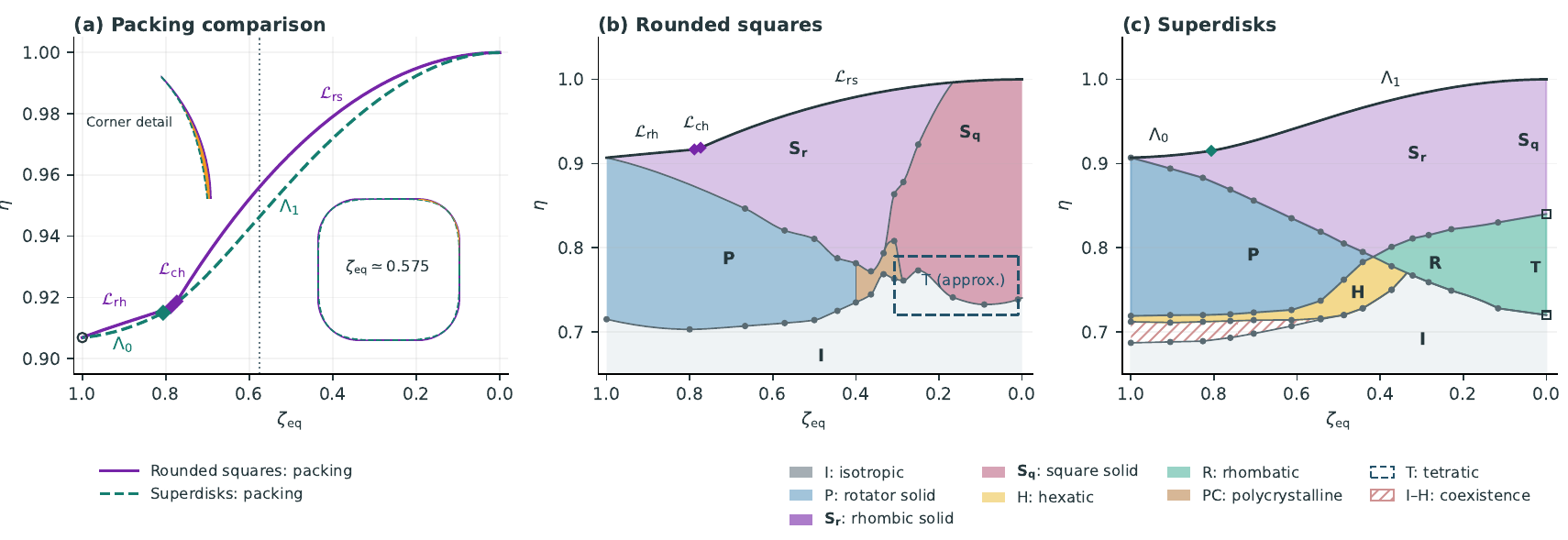}
 \caption{Packing curves and phase maps for rounded squares and superdisks
 on the common equivalent-roundness scale of
 Eq.~\ref{eq:equivalent-roundness}.
 (a) Packing curves over the full shape interval.
 The open circle marks the common disk endpoint;
 filled diamonds mark branch changes. $\mathcal L_{\mathrm{rh}}$,
 $\mathcal L_{\mathrm{ch}}$, and $\mathcal L_{\mathrm{rs}}$ denote the
 conjectured optimal rounded-square branches \cite{Carmichael2013Chirality};
 $\Lambda_0$ and $\Lambda_1$ denote the superdisk branches
 \cite{Jiao2008SuperdiskPackings}.
 Overlaid contours at $\zeta_{\mathrm{eq}}\simeq0.575$, near the maximum
 packing-density difference, have equal principal-axis extent. The
 enlarged corner detail highlights their small separation in orange.
 Panels (b,c) show occupied-area fraction $\eta$ versus
 $\zeta_{\mathrm{eq}}$; black curves show packing densities, and
 phase-boundary lines are guides to the eye.
 (b) Rounded-square phase map \cite{B12}. The disk point is taken from this coarse map, which does not resolve the hexatic region. The dashed outline
 reproduces the source's approximate tetratic region.
 (c) Superdisk phase map \cite{P2020_12_PRE}, supplemented at the
 square limit by isotropic--tetratic and tetratic--solid endpoints \cite{B19}.
 Open squares mark these larger-system endpoints. T denotes the
 tetratic square limit and $S_q$ the square solid above it;
 finite-$q$ ordered solids are grouped. Lower hatching marks
 fluid--hexatic coexistence.
 Source readings and their precision are documented in
 Sections~S1, S2, and S5 of the SM.}
 \label{fig:packing-map-comparison}
\end{figure*}

\subsection{Rounded squares and superdisks: subtle contour differences, distinct ordering}
\label{sec:packing-comparison}

Monodisperse planar rounded squares and superdisks both interpolate
between disks and squares while preserving fourfold symmetry.
Rounded squares have straight sides joined by circular arcs, whereas
finite-$q$ superdisks have continuously curved sides. We compare
the two families by matching the ratio $R$ of the diagonal to the
axial center-to-contour distance. This defines an equivalent corner
roundness
\begin{equation}
 \begin{gathered}
 \zeta_{\mathrm{eq}}=\frac{\sqrt{2}-R}{\sqrt{2}-1},\\
 R_{\mathrm{RS}}=\sqrt{2}-(\sqrt{2}-1)\zeta,\qquad
 R_{\mathrm{SD}}=2^{1/2-1/q}.
 \end{gathered}
 \label{eq:equivalent-roundness}
\end{equation}
Thus $\zeta_{\mathrm{eq}}=\zeta$ for rounded squares, while the
superdisk exponent is mapped onto the same scale, with one for a disk
and zero for a square.

Figure~\ref{fig:packing-map-comparison}(a) compares the conjectured
optimal rounded-square packing construction
\cite{Carmichael2013Chirality} with the maximum superdisk packing
\cite{Jiao2008SuperdiskPackings}. The curves share the exact disk and
square endpoints and remain close throughout the interval.
Their largest separation is approximately $0.01$ in occupied-area
fraction, at $\zeta_{\mathrm{eq}}\simeq0.575$, with the rounded-square
candidate denser. The overlaid contours at
$\zeta_{\mathrm{eq}}\simeq0.575$ show that even near this maximum their
contours differ only slightly at equal principal-axis extent. The enlarged corner
detail reveals the small local separation that matching the axial and
diagonal distances leaves unresolved.

The phase maps expose a more consequential difference than a shift
of transition densities. Whereas the contours in panel (a) illustrate
the largest packing-density separation, the contrast in ordering is
most apparent in a different shape interval, around
$\zeta_{\mathrm{eq}}\simeq1/3$. There, rounded-square simulations
report a polycrystalline region (whose equilibrium status remains
unresolved) with rhombic or square-like crystallites
and more loosely hexagonally packed regions \cite{B12}
[Fig.~\ref{fig:packing-map-comparison}(b)]. In the corresponding
intermediate-roundness range, superdisks instead exhibit homogeneous
hexatic and rhombatic fluids at successive densities, followed by a
rhombic solid on compression \cite{P2020_12_PRE}
[Fig.~\ref{fig:packing-map-comparison}(c)]. The two fluids differ in
both bond and body order, with algebraic fourfold body correlations
appearing in the rhombatic fluid \cite{P2020_12_PRE}. Thus subtle contour
differences accompany changes in the type of order and its organization
into homogeneous fluids or heterogeneous crystalline domains.

These results make small contour changes a demanding test for theory.
Neither the common particle symmetry, the matched radial ratio, nor
the proximity of the packing curves specifies the observed sequence
of phases. Straight sides and distributed curvature can change the
competition between local fourfold and sixfold arrangements; their
role in the different melting sequences has also been suggested in
the superdisk study \cite{P2020_12_PRE}. Our comparison does not isolate
that mechanism. The theoretical challenge is to predict when competing
local arrangements produce polycrystalline domains and when they
support homogeneous fluids with distinct orientational order. This
requires resolving their collective correlations and relative free
energies, beyond reproducing packing endpoints or transition densities.

\subsection{Degeneracy and nonperiodic dense states}
\label{sec:packing-degeneracy}
 Close packing can also admit an extensive multiplicity of arrangements.
Planar hard rhombi with a $60^\circ$ acute angle form dense nonperiodic
structures related to random pairings of equilateral triangles
\cite{P2024_02_CMS}; rectangles of aspect ratio two admit random domino
tilings \cite{B08}, while planar dimers of equal tangent disks exhibit
an entropy-stabilized nonperiodic solid \cite{Wojciechowski1991Dimers}.
These systems share a configurational contribution from the number of
distinct close-packed arrangements, although their residual entropies
are different \cite{Wu2006LatticeDimers}.
The mechanism extends to integer aspect ratios $n:1$ for rectangles,
as in fully packed lattice rods \cite{DharRajesh2021FullyPackedRods}.
Section~S6 constructs analogous families for rigid straight chains
of $n$ equal tangent disks on the triangular disk lattice and gives
a positive entropy bound for both constructions at every integer $n\ge2$. Their stability at
finite pressure still requires a free-energy comparison.

Early mechanical simulations of tangent dimers and cyclic
trimers showed that the constituent disks formed a triangular lattice
at close packing, yet the centers of mass and orientations of the
dimers and trimers lacked periodic order
\cite{Branka1985DimersTrimers}. For planar hard dumbbells made of two
equal disks, a subsequent free-volume analysis predicted an aperiodic solid near the tangent
limit \cite{Wojciechowski1987FreeVolume}, anticipating the simulation
results for tangent dimers \cite{Wojciechowski1991Dimers}. When the
center separation was $0.924$ times the disk diameter, Monte Carlo
free-energy calculations showed that configurational degeneracy
stabilizes the aperiodic solid between the fluid and a denser solid
\cite{Wojciechowski1992Dumbbells}.

Nonconvex tiles illustrate two routes to nonperiodicity.
Two L-trominoes fill a $2\times3$ block \cite{Ash2004Trominoes}.
Repeating either filling tiles the plane periodically, while independent
choices give $s_{\rm conf}/k_{\rm B}\geq(\ln 2)/2$ per tromino
(Fig.~S2(d)). The hat forces aperiodicity and requires both mirror
images \cite{Smith2024Hat}. The Spectre forces aperiodicity with a
single handedness \cite{Smith2024Spectre}. Mechanical metamaterials based on hat tilings
exhibit a near-zero Poisson's ratio under compression \cite{Clarke2023Hat}.

\subsection{From packing candidates to equilibrium simulations}
\label{sec:packing-sampling}

Maximum-packing structures and dense candidates provide starting
states for decompression scans independent of fluid-initialized runs.
For periodic candidates, the simulation cell is built by repeating
the packing unit cell.
The kite study follows this route by decompressing ASX tilings in NPT
and checking nearby states in NVT \cite{Hou2020Kites}.

Pressure REMC samples replicas at
 different pressures and exchanges their configurations and simulation
 cells, facilitating rearrangements at lower pressures while preserving
 the target ensembles
 \cite{P2009_10_JCP,P2018_10_PCCP,P2025_12_CPC}.
 A practical convergence test compares independent REMC runs initialized
 from isotropic fluids and dense packing candidates over the same
 pressure range. Agreement in density and order distributions,
 positional and orientational correlations, and phase assignments
 supports convergence but does not establish exhaustive sampling.
 For nearby contours, the contrast in Section~\ref{sec:packing-comparison}
 makes it especially important to test competing orders independently,
 rather than assume that a phase sequence transfers between shapes.
 Repeated pressure-range traversal, competing starting structures,
 longer runs, larger systems, and variable cell shape where appropriate
 strengthen this check \cite{Frenkel2013DarkSide}. Where phase competition remains unresolved,
free-energy comparisons provide an additional test
\cite{FrenkelLadd1984FreeEnergy,NoyaCondeVega2008MolecularFreeEnergy}.
Independent algorithms provide another check, as in the agreement between Monte Carlo and molecular dynamics for hard disks \cite{B05}.

Conversely, simulations can suggest packing structures before an
analytical construction is available. Jiao et~al. used particle-growth,
event-driven molecular dynamics in a deformable periodic cell to
guide their superdisk packing constructions
\cite{Jiao2008SuperdiskPackings}. They describe searching
relatively small systems with different particle numbers in the cell
to find sizes compatible with the emerging repeating structure.
Variable-cell Monte Carlo provides a general method for generating
small-cell candidate solid structures \cite{Filion2009CrystalPrediction}.
Larger-system stability and melting tests must then resolve competing
structures and long-distance fluctuations.

\subsection{Disordered packings: preparation and size dispersity}

Jamming requires mechanical stability
against specified particle motions and, for strict jamming, cell
strains \cite{B18}. Random sequential adsorption (RSA) saturates
through irreversible insertions without rearrangements
\cite{Evans1993RSA}. Random close packing (RCP) denotes a
preparation-dependent disordered packing reference
\cite{Torquato2000RCP,Donev2004JammingProtocolComment}, and the maximally
random jammed (MRJ) approach minimizes a stated order metric subject
to a jamming constraint \cite{Torquato2018PackingPerspective}.

Monodisperse disks crystallize readily because local triangular
order fits the densest planar lattice. Rapid Lubachevsky--Stillinger
particle growth commonly produces polycrystalline disks near
$\eta\simeq0.88$, whereas the same method readily produces disordered
sphere packings in 3D \cite{B18}. Disordered monodisperse disk
jamming nevertheless exists. For instance, sequential linear programming produced isostatic MRJ packings near $\eta\simeq0.826$ in systems of order
$10^2$ particles \cite{Atkinson2014MonodisperseMRJ}.
Size bidispersity or continuous polydispersity makes disordered
planar packings easier to prepare by suppressing crystallization
\cite{B18}.

For continuously size-polydisperse hard disks, SWAP Monte Carlo,
which includes trial exchanges of particle sizes, can equilibrate a dense fluid before rapid compression traps it
in a glass. The resulting glass pressure branch lies above the
fluid reference at equal area fraction and approaches a jammed
endpoint \cite{LiaoBerthier2019DiskGlasses}. Thus glass formation
precedes the pressure divergence at jamming. This separation also
occurs in size-polydisperse spheres in 3D, where different preparations
give different divergence densities \cite{BerthierWitten2009GlassJamming}.
Near jamming, the disk glasses show aging and hierarchical relaxation
across an avoided Gardner transition \cite{LiaoBerthier2019DiskGlasses},
providing a planar example of the broader glass--jamming connection
\cite{Berthier2019Gardner}.

A specifically 2D complication is that long-wavelength Mermin--Wagner
fluctuations move neighboring particles together without local cage
escape. For size-bidisperse hard disks, subtracting the mean neighbor
displacement separates this motion from structural relaxation
\cite{Illing2017MerminWagner}. These cage-relative measurements also
characterize continuously polydisperse disk glasses
\cite{LiaoBerthier2019DiskGlasses}.

Beyond relaxation, size dispersity also changes the density reached
at jamming. Equation-of-state mappings offer approximate density
estimates for planar mixtures \cite{Santos2017PolydisperseDiskEOS}.
For binary disks, Santos and L\'opez de Haro map the monocomponent
random-close-packing fraction to that of the mixture using the
reduced third virial coefficient. At diameter ratios $1.4$, $1.7$,
$2$, and $3$, their predictions better reproduce composition-dependent
simulation data \cite{A29} than earlier proposals
\cite{Brouwers2025BinaryHyperspheres,Zaccone2025PolydisperseDisks}.

Their conjectured extension to log-normal disk diameters gives
$\eta_{\mathrm{RCP}}(s)=\eta_{\mathrm{mono}}+
(1-\eta_{\mathrm{mono}})\mu(s)$, where $s$ is the logarithmic diameter
width and $\mu$ is the third-virial-based parameter. With the operational reference
$\eta_{\mathrm{mono}}=0.844$, the estimate can exceed
$\pi/\sqrt{12}$ and formally approaches unity as $\mu(s)\to1$
\cite{A29}. The continuous-distribution extension awaits simulation
tests, especially for broad tails, and requires comparable preparation
protocols for the mixture and its monocomponent reference \cite{A29}.

Direct optimization also yields disordered disk packings above the
monodisperse triangular-lattice reference. Two studies optimize particle sizes
in periodic 2D cells with soft harmonic repulsion, approaching
nonoverlapping jamming. Bolton-Lum et~al. obtain fully triangulated
amorphous packings at $\eta_J\simeq0.910$, while their initially
log-normal radii evolve from $20\%$ polydispersity to an approximately
log-normal distribution of width $26\%$ \cite{BoltonLum2026IdealDiskPacking}.
For that width, the RCP mapping gives $\eta_{\mathrm{RCP}}\simeq0.850$
\cite{A29}, close to the conventionally prepared value $0.849$ for
the final distributions \cite{BoltonLum2026IdealDiskPacking};
Section~S7 documents the evaluation.
Fan et~al. instead combine SWAP-assisted cooling and steric-order
optimization, starting from a truncated distribution
$P(\sigma)\propto\sigma^{-2}$, and reach a noncrystalline unjamming
fraction $\eta_J\simeq0.909$ \cite{Fan2026IdealNoncrystals}.
These evolving size distributions do not directly test a mapping for
a prescribed distribution.

For anisotropic particles, rotational constraints add to the effects
of size dispersity and preparation.
Even without size dispersity, simulations of planar Penrose kites with
steep soft-repulsive interactions access metastable disordered states
under compression, with distinct translational and rotational relaxation
mechanisms \cite{Li2019PenroseKiteDynamics}.
For hard ellipses, jammed density and local alignment depend on
aspect ratio and size dispersity \cite{A06}; RSA contact geometry
crosses from tip/side to side-to-side near $\kappa\simeq2.4$
\cite{A07}, close to the equilibrium nematic threshold
\cite{P2014_05_JCP}, though a connection remains untested.
Size-bidisperse ellipses with a common aspect ratio can jam with
fewer contacts than a count of degrees of freedom would suggest. In this case,
curvature blocks motions apparently allowed by a linearized analysis
\cite{Donev2007Hypostatic}. Particle-growth molecular dynamics is
one route to these jammed states \cite{Donev2005EllipsesEllipsoids}.

For planar hard ellipses with continuous size dispersity and a common
aspect ratio, a recent preprint combines particle growth and SWAP
Monte Carlo in a periodic cell. The initial minor-axis lengths $\sigma$
are drawn from $P(\sigma)\propto\sigma^{-2}$ on
$[\sigma_{\min},\sigma_{\max}]$, with
$\lambda=\sigma_{\max}/\sigma_{\min}$. The $N=10^4$ packing at
$(\kappa,\lambda)=(1.15,1.65)$ reaches $\eta_J=0.9070$, just above
$\pi/\sqrt{12}\simeq0.9069$; the estimated crossing occurs at
$\lambda\simeq1.63$ \cite{Trlak2026PolydisperseEllipses}.
Local bond-hexatic and intermediate-range nematic order vary with elongation
and dispersity, but the examined metrics show no sharp structural
change at this crossing. The optimizer does not exclude denser
fractionated solids \cite{Trlak2026PolydisperseEllipses}.

\section{Shape, collective order, and open questions}

How much of the observed phase behavior can pair geometry predict,
and where do collective correlations become essential?

\subsection{Excluded area as a predictor of orientational ordering}
\label{sec:excluded-area-comparison}

\textit{Matched excluded areas and collective correlations.} Which shapes
restrict one another's orientations in similar ways? For two planar
convex particles at relative orientation $\Delta\phi$, the excluded area is
$A_{\mathrm{ex}}(\Delta\phi)=\frac{1}{2}\int_0^{2\pi}
r_c^2(\theta,\Delta\phi)\,d\theta$, where $r_c$ is the center-to-center
distance at contact along the polar direction $\theta$.
Geigenfeind and de las Heras use this function to compare very
different planar contours \cite{Geigenfeind2019ExcludedArea}.
Taylor shows that distinct planar convex bodies can have identical
excluded-area functions \cite{Taylor2019ExcludedArea}.
Even when the excluded area agrees at every relative orientation,
the arrangements available to three or more particles can differ
\cite{Geigenfeind2019ExcludedArea}. Such shapes may therefore have
different phase diagrams. Higher virial terms offer one way to probe
how correlations beyond pairs affect phase stability. In theories for
monodisperse hard right isosceles triangles, including terms through the
fourth virial coefficient enhances octatic correlations without
stabilizing a strictly octatic phase
\cite{Velasco2023FourthVirial}.
The rounded-square--superdisk comparison
(Section~\ref{sec:packing-comparison}) motivates such a test, although
matching their radial ratio does not match their angular excluded areas.
Comparing nearby contours with closely matched angular excluded areas
at matched scaled densities, then measuring body correlations, local
arrangements, and higher virial coefficients, would help distinguish
changes already encoded in pair geometry from those requiring
correlations beyond pairs.

\textit{Angular mode selection and onset density.} Reported
orientational onsets first provide a test of a fixed theoretical
reference, without fitted parameters. For identical convex particles,
the angular excluded area can be written as \cite{Taylor2019ExcludedArea}
\begin{equation}
 A_{\mathrm{ex}}(\Delta\phi)=\langle A_{\mathrm{ex}}\rangle
 -A_p\sum_{m\geq1}\chi_m\cos(m\Delta\phi).
 \label{eq:excluded-area-modes}
\end{equation}
Here $\langle A_{\mathrm{ex}}\rangle=(2\pi)^{-1}
\int_0^{2\pi} A_{\mathrm{ex}}(\theta)\,d\theta$ is the uniform average
over relative orientations. The particle area is $A_p$, and the signed coefficients $\chi_m$
measure the angular contributions of the contour. Odd modes vanish for centrally
symmetric contours. For kites, they are retained. The even coefficients
$\chi_2$ and $\chi_4$ quantify the twofold and fourfold components.

In SPT, $\Lambda_m(\eta)$ is the linear
response factor for an orientational perturbation of mode $m$ at
area fraction $\eta$ \cite{B24}. The isotropic fluid loses stability
to that mode when $\Lambda_m$ reaches unity. For $\chi_m>0$, the
corresponding bifurcation area fraction is $\eta_m^{\mathrm{SPT}}$:
\begin{equation}
 \Lambda_m(\eta)=\frac{\eta}{1-\eta}\frac{\chi_m}{2},
 \qquad \eta_m^{\mathrm{SPT}}=\frac{2}{2+\chi_m}.
 \label{eq:mode-bifurcation}
\end{equation}
Among modes 2
and 4, the larger coefficient gives the lower bifurcation density.
However, a branch can remain metastable if another order intervenes.

\begin{figure*}[t]
\centering
\includegraphics[width=\textwidth]{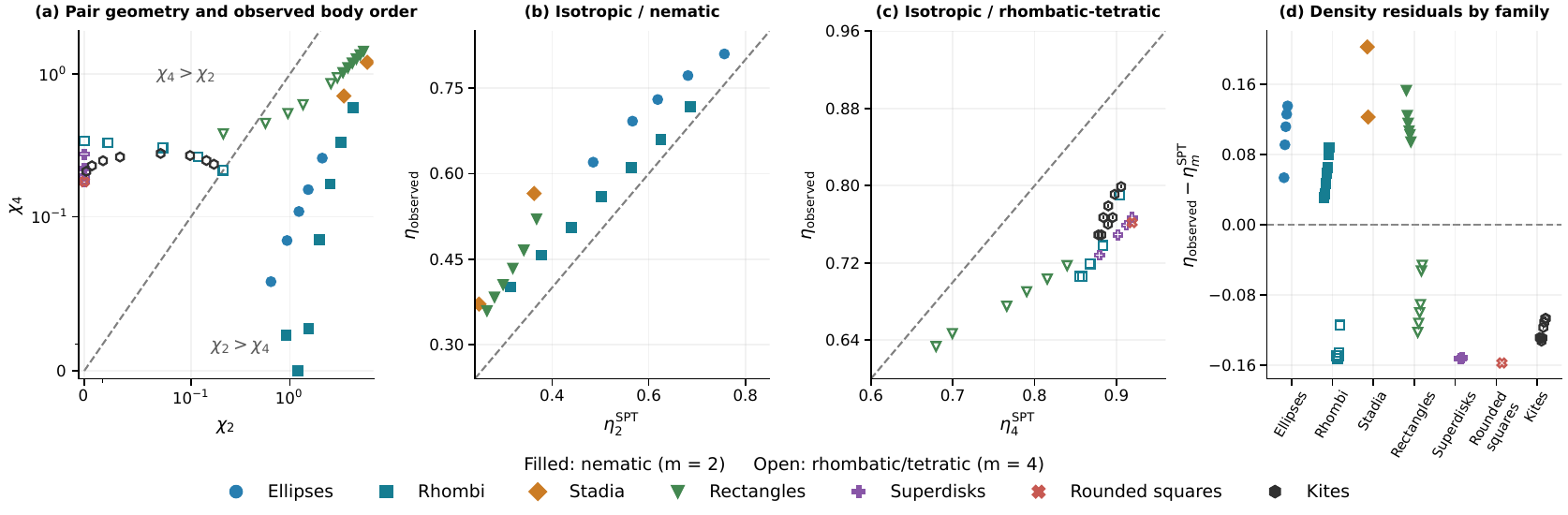}
\caption{Mode-resolved excluded-area comparison.
(a) Geometric coefficients $\chi_2$ and $\chi_4$. The dashed line marks
 equal bifurcation densities for these two modes. Filled (open) symbols denote the 20 nematic (24 rhombatic/tetratic) onsets. (b,c) Reported area fractions versus the corresponding SPT bifurcation from Eq.~\ref{eq:mode-bifurcation}. Dashed lines indicate equality. (d) Density residuals, with small horizontal offsets for readability. Colors and shapes identify families in every panel. Sources: ellipses \cite{P2014_05_JCP}, rhombi \cite{P2024_02_CMS}, stadia \cite{B07}, rectangles \cite{DertliSpeck2025}, superdisks \cite{P2020_12_PRE}, rounded squares \cite{B12}, and kites \cite{Hou2020Kites}. }
\label{fig:excluded-area-modes}
\end{figure*}

Figure~\ref{fig:excluded-area-modes} compares these two modes with
44 reported onsets in monodisperse, one-component systems of freely
translating and rotating planar hard particles. The nematic subset
contains ellipses \cite{P2014_05_JCP}, rhombi \cite{P2024_02_CMS},
stadia \cite{B07}, and rectangles \cite{DertliSpeck2025}.
The rhombatic/tetratic subset contains rhombi \cite{P2024_02_CMS},
rectangles \cite{DertliSpeck2025}, superdisks \cite{P2020_12_PRE},
rounded squares \cite{B12}, and kites \cite{Hou2020Kites}.
For rhombatic fluids this tests the fourfold body component, without
predicting the accompanying bond order.

For rectangles with $\kappa>(3+\sqrt5)/2\simeq2.62$, SPT predicts
a lower bifurcation density for the nematic mode than for the tetratic
mode \cite{B24}. Yet five of the six sampled tetratic onsets occur
in this aspect-ratio range \cite{DertliSpeck2025}. Their open symbols therefore
lie on the twofold-favored side of Fig.~\ref{fig:excluded-area-modes}(a).
The remaining sampled nematic and rhombatic/tetratic onsets lie on
the side favored by their corresponding mode.

The density comparison reveals a second distinction. All 20 nematic
estimates lie above $\eta_2^{\mathrm{SPT}}$, with
$\Delta\eta=\eta_{\mathrm{observed}}-\eta_m^{\mathrm{SPT}}$
approximately $+0.03$ to $+0.20$. All 24 rhombatic/tetratic estimates
lie below $\eta_4^{\mathrm{SPT}}$, with residuals approximately
$-0.16$ to $-0.05$. These signs survive the density-perturbation
sensitivity check in the SM. The offsets vary with family
and shape, so a single additive density correction cannot align
these boundaries with the SPT reference.

As a separate empirical test, the opposite shifts in panels (b,c)
of Fig.~\ref{fig:excluded-area-modes} motivate rescaling the
excluded-area contribution for each mode. This replaces $\chi_m$
by $g_m\chi_m$ in Eq.~\ref{eq:mode-bifurcation}.
In the present analysis, averaging the factors required to match
individual onsets gives
$g_2=0.663$ and $g_4=2.413$. On the same data, this reduces the
root-mean-square error in area fraction from $0.106$ to $0.039$ for
nematic onsets and from $0.127$ to $0.060$ for rhombatic and tetratic
onsets, with systematic differences remaining across particle families.
For rectangles, this correction shifts the predicted mode crossover to
$\kappa\simeq12.63$. Comparing with the published onsets
\cite{DertliSpeck2025}, the corrected model favors the tetratic mode
at all six tetratic onsets but also at three of the six nematic onsets.

A complementary test (Fig.~S1 and Section~S4.2 of the SM) compares
particle families in shared excluded-area coordinates for each
transition. This brings isotropic--rhombatic/tetratic onsets into
closest agreement, with smaller gains for nematic and bond-hexatic
onsets and the least improvement for solidification. Differences
between families persist, particularly for body ordering within solids.

\subsection{Collective order and melting mechanisms}

\textit{Collective units of orientational order.} In theories of
planar hard rectangles, three-body correlations shift the
nematic--tetratic balance \cite{B09}. Small groups of elongated
rectangles can act as nearly square units, favoring a tetratic
phase \cite{Geigenfeind2019ExcludedArea}. An extended SPT model
represents monodisperse hard rectangles through a prescribed distribution of parallel-particle clusters, enhancing tetratic stability \cite{MartinezRaton2009Clustering}. Collective block
rotations also appear in recent rectangle simulations
\cite{DertliSpeck2025}. The rhombus, kite, rounded-triangle, and arc examples discussed above
extend this question to motifs with several particles, chiral pairs,
and filaments. Close-packing multiplicity provides a related but distinct
source of collective entropy (Section~\ref{sec:packing-degeneracy}).
Identifying the relevant unit---a particle, pair, local group, or
layer---requires distinguishing persistent groups from temporary
local motifs.

Can planar hard particles melt along a KTHNY-like or mixed
route through a fluid with genuinely threefold orientational order?
A test would be to look for algebraic decay of third-harmonic
orientational correlations alongside short-range positional order.
Sixfold correlations alone cannot distinguish this possibility from
the hexatic order of equilateral triangles \cite{B19}.

\textit{Elasticity, defects, and transition order.} Correlations and
finite-size tests can identify a continuous transition, but no known
geometric criterion predicts its occurrence across these models.
For the solid--hexatic transition in the
KTHNY scenario, elastic response and the free-energy cost of defect
cores help determine whether bound dislocations can separate
continuously \cite{B30,B31,B32}. A competing mechanism is the
formation of grain boundaries, lines of defects separating regions
with different lattice orientations. Chui's theory produces
first-order melting by this route \cite{Chui1983GrainBoundary}.
For hard particles these costs are only entropic.
Dynamic shape changes already provide a way to probe this response.
Dertli and Speck transform equal-area planar hard squares into rectangles
at fixed packing fraction using two time-dependent protocols. A smooth
morphing protocol can retain metastable tetratic order beyond its
equilibrium window, whereas a cascading protocol inspired by DNA origami
can arrest before reaching the target shape because intermediate
geometries reduce the available space \cite{DertliSpeck2026ShapeChanges}.
Inferring equilibrium order from such protocols requires checking
relaxation after each shape change.
For rounded squares and superdisks (Section~\ref{sec:packing-comparison}),
continuously varying the contour between the two families while
tracking elastic response, defect costs, and crystalline domain
lifetimes could reveal why their melting routes differ.

\section{Conclusions and outlook}

Monodisperse planar hard particles exhibit a remarkable diversity of melting
routes. Regular pentagons melt directly into an isotropic fluid \cite{B19},
disks pass through a hexatic fluid \cite{B04,B05}, and certain superdisks
pass through successive rhombatic and bond-hexatic fluids \cite{P2020_12_PRE}.
Both steps of a two-stage melting process can be continuous, as in the
KTHNY scenario \cite{B30,B31,B32} and in squares, equilateral triangles,
and regular hexagons \cite{B19}. On decompression, a continuous transition
precedes a first-order one in disks \cite{B04,B05} and regular polygons
with 7--14 sides \cite{B19}. Truncated rhombi can show the reverse
sequence \cite{Jiang2023TruncatedRhombs}. Solid--solid transitions may
involve a plastic solid \cite{B12}, which can retain preferred particle
orientations \cite{Shen2019PolygonPlasticSolids}. Rectangles
\cite{DertliSpeck2025} and stadia \cite{A02} can also form smectics.
Even at fixed particle symmetry, subtle differences in contour curvature
accompany distinct melting routes in rounded squares and superdisks
(Section~\ref{sec:packing-comparison}).

Particle tracking in colloidal monolayers shows why positional, bond,
and body correlations must be measured separately. In rhombic platelets,
for example, the particle orientations can be offset from the lattice
directions \cite{Zhao2012Rhombi}. Close packing supplies candidate
solids whose stability at finite pressure depends on free-energy
differences. Degenerate packings can favor nonperiodic solids through
configurational entropy \cite{Wojciechowski1991Dimers}, while the density
reached at jamming also depends on preparation and size dispersity
\cite{B18}.

The dependence of excluded area on relative orientation links particle
contour to the competition between nematic and fourfold body order.
Across the 44 onsets compared in Fig.~\ref{fig:excluded-area-modes},
SPT underestimates every nematic onset density and overestimates every
rhombatic or tetratic one. It also favors nematic order at several
tetratic onsets of rectangles. Rescaling the angular contributions
reduces density errors on the same data but leaves errors in mode
selection. These discrepancies motivate testing how correlations among
three or more particles shift the balance between competing orders.

Further simulations are needed both to test reported boundaries and to
complete the phase maps. The superellipse survey samples only two contour
exponents, $q=1.4$ and $4$ \cite{A03}. Near the disk limit, larger systems
are needed to establish whether a narrow hexatic phase persists in hard
ellipses \cite{P2014_05_JCP}. For stadia, the crossover to nematic order
near $\kappa\simeq8$ and the phase reached on compressing the nematic
at large $\kappa$ remain unresolved \cite{B07}. The kite map holds one
angle at $72^\circ$ \cite{Hou2020Kites}. Varying both angles would test
how far its ordering sequences extend. Nonconvex contours, mixtures,
and systems with size or shape dispersity widen the scope of these questions.

Which contour features stabilize intermediate phases, and which
melting steps, if any, become first order? Simulations that vary
shape systematically could address both questions by tracking local
bond and body correlations alongside elastic response and defect
formation.

\section*{Supplementary Material}
The SM and the Python descriptor program are available as ancillary files on arXiv.
See the SM for source conventions and reading
precision (S1), simulation descriptors (S2), rounded-square and rounded-triangle lattice
constructions (S3), mode-resolved and empirical excluded-area comparisons,
their interpretation, and a reusable descriptor code (S4), tabulated density, pressure, and
lattice-angle data (S5), pairing constructions and configurational
entropy bounds at close packing (S6), and the log-normal disk-packing
estimate (S7).

\section*{Use of artificial intelligence}
ChatGPT and Codex (OpenAI; Sol 6.1 and Astra 6 models) were used under
the author's supervision to assist with literature synthesis, geometric derivations,
code development, numerical checks, figure preparation, and drafting
and revision. This assistance supported comparisons across heterogeneous
sources and the development of reproducible calculations.
The SM documents source provenance, numerical
methods, and verification procedures. The author retains responsibility
for the source attribution, analyses, interpretations, and final text.

\section*{Author declarations}
\subsection*{Conflict of interest}
The author has no conflicts to disclose.

\subsection*{Author contributions}
Gerardo Odriozola: Conceptualization; Data curation; Formal analysis;
Methodology; Software; Validation; Visualization; Writing---original
draft; Writing---review and editing.

\section*{Data availability}
The data supporting the comparisons in this review are provided in the
article and its SM, together with references to the
source publications. The SM also includes the
geometric-descriptor calculation code.

%

\end{document}